\documentclass[11pt,letterpaper]{article}
\usepackage[T1]{fontenc}
\usepackage{lmodern}
\usepackage{microtype}
\usepackage[left=69.84bp,right=69.84bp,top=59.76bp,bottom=74bp,footskip=24bp]{geometry}
\usepackage{amsmath,amssymb,amsthm,aliascnt,enumitem}
\usepackage{booktabs,tabularx}
\usepackage[numbers,square]{natbib}
\usepackage[unicode,hidelinks,bookmarksnumbered]{hyperref}
\hypersetup{pdftitle={Almost Tight Bounds on the Approximability of Weighted k-Set Packing},
  pdfauthor={Mengyan Hu, Jiaxuan Ma, Jiajing Wu, An Zhang},pdflang={en}}
\theoremstyle{definition}
\newtheorem{definition}{Definition}
\newaliascnt{theorem}{definition}
\newtheorem{theorem}[theorem]{Theorem}
\aliascntresetthe{theorem}
\newaliascnt{lemma}{definition}
\newtheorem{lemma}[lemma]{Lemma}
\aliascntresetthe{lemma}
\newaliascnt{corollary}{definition}
\newtheorem{corollary}[corollary]{Corollary}
\aliascntresetthe{corollary}
\newtheorem*{graphcorollary}{Corollary}
\title{Almost Tight Bound for Weighted $k$-Set Packing}
\author{Mengyuan Hu\thanks{School of Mathematical Sciences, Hangzhou Dianzi University, Hangzhou 310018, China. Email adresses: \texttt{\{2341070105,245070122,265070205,anzhang,chenyong\}@hdu.edu.cn}} \and Jiaxuan Ma$^\ast$ \and Jiajing Wu$^\ast$ \and An Zhang$^\ast$\thanks{Corresponding author.} \and Yong Chen$^\ast$}
\date{}

\begin{document}

\maketitle
\begin{abstract}
We give a deterministic approximation algorithm for weighted $k$-set packing with arbitrary positive real weights, where $k$ is part of the input.
For every fixed $\varepsilon>0$, the approximation factor is $(1/4+\varepsilon)k+L$, where $L$ depends only on $\varepsilon$.
Given the conflict graph of the $n$ sets, the algorithm rounds a local configuration linear program using $n^{O_\varepsilon(1)}$ exact real arithmetic operations and comparisons. The exponent is independent of $k$.
The same guarantee holds for maximum-weight independent set in graphs with positive real vertex weights and no induced $K_{1,k+1}$.
In the standard Turing model, we prove three hardness results for every fixed $0<\varepsilon_{\rm h}<1$ and every sufficiently large fixed integer $k$.
For deterministic polynomial-time algorithms, a randomized reduction rules out a $(1-\varepsilon_{\rm h})k/4$-approximation under ${\rm NP}\ne{\rm ZPP}$, and a deterministic reduction rules out a $(1-\varepsilon_{\rm h})k/8$-approximation under ${\rm P}\ne{\rm NP}$.
The same randomized reduction shows that, under ${\rm NP}\ne{\rm RP}$, no randomized polynomial-time algorithm achieves a $(1-\varepsilon_{\rm h})k/4$-approximation with probability at least $2/3$ on every input.
All three lower bounds hold for unit-weight $k$-dimensional matching and hence for unweighted $k$-set packing.
For binary-encoded rational weights, the algorithm and the hardness result for unit-weight instances together show that, under ${\rm NP}\ne{\rm ZPP}$, the leading coefficient $1/4$ is asymptotically optimal for deterministic polynomial-time approximation.
\end{abstract}

\section{Introduction}
\subsection{Problem and main result}
\begin{definition}[Weighted $k$-set packing]\label{def01}
The input consists of $n\ge1$ indexed sets $C_1,\ldots,C_n$ over a finite ground set.
Each set satisfies $1\le |C_i|\le k$ and has a positive real weight $w_i$.
An index set $H$ is a packing if its sets are pairwise disjoint. The weight of $H$ is $w(H)=\sum_{i\in H}w_i$.
Let ${\rm OPT}=\max_H w(H)$, where the maximum is over all packings.
An algorithm has approximation factor $\rho$ if the packing $I_{\rm out}$ it returns satisfies ${\rm OPT}\le \rho\,w(I_{\rm out})$.
\end{definition}
The problem is equivalent to finding a maximum-weight matching in a hypergraph of rank at most $k$.
Greedily choosing sets in nonincreasing order of weight gives a $k$-approximation.
Each chosen set blocks at most $k$ sets of an optimal packing, each of weight at most that of the chosen set~\cite{Hoc83}.
The ratio can approach this bound even when the weights are arbitrarily close.
For $k\ge2$, take a $k$-element set $C_1$ with weight $1<w_1<2$ and give each of its singleton subsets weight $1$.
The greedy algorithm chooses only the $k$-element set, whereas an optimum packing consists of all the singletons.
The ratio of the optimum weight to the greedy weight is $k/w_1$ and tends to $k$ as $w_1$ approaches $1$ from above.

In the local search of Thiery and Ward, the exchange size grows with $k$, so the exponent in the enumeration time also grows with $k$~\cite{TW23}.
Our algorithm enumerates subsets of at most $L$ vertices and tests each candidate for independence.
When constructing the configuration linear program, it considers $O(n^L)$ candidates per center.
During rounding, each retention step also examines only $O(n^L)$ candidates.
Since $L$ depends only on the desired accuracy, the exponent is independent of $k$.
\begin{theorem}[Asymptotic coefficient of the approximation ratio]\label{thm02}
For every fixed $\varepsilon>0$, weighted $k$-set packing with $k$ as part of the input admits a deterministic algorithm that returns a packing $I_{\rm out}$ satisfying
\[
{\rm OPT}\le\bigl((1/4+\varepsilon)k+L\bigr)w(I_{\rm out}),
\]
where $L$ depends only on $\varepsilon$.
Given the conflict graph, or counting each set-intersection query as one operation, the algorithm uses $n^{O_\varepsilon(1)}$ operations.
Each real arithmetic operation and comparison costs one unit. The bound is independent of the magnitudes and ratios of the weights.
If the input lists the elements of each set, the time to construct the conflict graph is additional.
\end{theorem}
\begin{graphcorollary}[Maximum-weight independent set in graphs with no induced $K_{1,k+1}$]
For every fixed $\varepsilon>0$, there is a deterministic algorithm that takes as input a simple undirected graph on $n\ge1$ vertices with positive real vertex weights.
For every integer $k\ge1$, if the graph contains no induced $K_{1,k+1}$, the algorithm returns an independent set with approximation factor at most $(1/4+\varepsilon)k+L$.
The algorithm uses $n^{O_\varepsilon(1)}$ operations.
\end{graphcorollary}
Section~\ref{sec34} proves Theorem~\ref{thm02} and the corollary.

\subsection{Related work}
\paragraph{Greedy algorithms and local search.}
Karp listed the decision version of set packing among the NP-complete problems~\cite{Kar72}, and Padberg studied the facial structure of the set packing polytope~\cite{Pad73}.
When $k=1$, choosing a maximum-weight copy of each distinct singleton gives an optimal packing.
In what follows, assume $k\ge 2$ and let $\varepsilon>0$ be the accuracy parameter.
For a weighted instance with $n$ sets, Hochbaum's $k$-approximation algorithm uses $O(n\log n+kn)$ operations, where $k$ is the maximum column sum of the incidence matrix~\cite{Hoc83}.
Arkin and Hassin showed that when the number of sets inserted in an exchange is bounded, the tight approximation factor for a local optimum is $k-1$ plus the reciprocal of that bound.
For every fixed $\varepsilon>0$, they obtained a polynomial-time $(k-1+\varepsilon)$-approximation algorithm~\cite{AH98}.
Starting from a greedy solution, Chandra and Halld\'orsson chose exchanges by the ratio of the weight inserted to the weight removed, improving the leading coefficient to $2/3$ for fixed $k$~\cite{CH01}.
Berman chose exchanges according to the increase in the sum of squared weights and obtained an approximation factor of $(k+1)/2+\varepsilon$~\cite{Ber00}.

\paragraph{Algorithms with \texorpdfstring{$k$}{k} as part of the input.}
Berman and Krysta inserted at most two sets per exchange and used as their potential the sum of a common power of the weights in the current packing.
By optimizing the exponent, they obtained an approximation factor of about $0.646k$ for $k\ge 5$~\cite{BK03}.
Chan and Lau rounded the standard matching linear program to obtain an approximation factor of $k-1+1/k$~\cite{CL12}.
Feldman and Ward used weight layers and constant-size exchanges for matroid $k$-parity, which includes set packing.
For a linear objective, their randomized algorithm returns a solution of expected weight at least ${\rm OPT}/((k+1)\ln 2+O(\varepsilon))$~\cite[Theorem~4.12]{FW26}.
Our algorithm processes vertices in blocks from highest to lowest weight. When choosing a packing within a block, it accounts for the effect on the remaining fractional solution.

\paragraph{Improvements for fixed \texorpdfstring{$k$}{k}.}
Neuwohner improved Berman's approximation factor to $(k+1)/2-1/63{,}700{,}992+\varepsilon$~\cite{Neu21}.
Thiery and Ward analyzed larger exchanges for the sum-of-squared-weights potential and obtained $k/2+1/6+o(1)$~\cite{TW23}.
Neuwohner combined weighted local search with an algorithm for unweighted packing to obtain $0.4986k+O(1)$~\cite{Neu23}.
Singer and Thiery combined weight bucketing with ordered local search. The packing $A$ returned by their randomized algorithm satisfies
${\rm OPT}\le\bigl((\ln 4)k/3+O(\sqrt{k})\bigr)\mathbb E[w(A)]$~\cite[Theorem~4]{ST26}.
Taziki and Zenklusen improved the factor to $(1-1/\sqrt{3})k+O(\log k)$ and gave a derandomization~\cite{TZ26}.
They grouped pairwise disjoint candidate sets that intersect the same heaviest conflicting set in a reference packing into a star configuration, allowing them to share the cost of removing that set.
Their implementation enumerates $O(n^{k+1})$ candidate configurations.
We enumerate only configurations of at most $L$ vertices in each closed neighborhood and require a vertex to have the same marginal in every neighborhood containing it.

\paragraph{The unweighted case.}
When all weights are $1$, Cygan used exchanges of bounded pathwidth to obtain a $(k+1)/3+\varepsilon$-approximation for every fixed $k\ge 3$ and $\varepsilon>0$~\cite{Cyg13}.
F\"urer and Yu obtained the same guarantee with a faster local search~\cite{FY14}.
Setting all weights to $1$ in Theorem~\ref{thm02} gives an approximation factor of $(1/4+\varepsilon)k+L$ with $k$ as part of the input.
For every fixed $0<\varepsilon<1/12$, this improves the unweighted bound above for all sufficiently large $k$.
Lee and Manurangsi asked whether the roughly twofold gap between the approximation and hardness bounds for unweighted maximum independent set can be closed as the number of leaves of the forbidden induced star tends to infinity~\cite[Section~5]{LM24}.
For graphs with no induced $K_{1,k+1}$, the corollary above brings the asymptotic leading coefficient in the weighted case arbitrarily close to $1/4$.
By Theorem~\ref{thm26}, under ${\rm NP}\ne{\rm ZPP}$ no deterministic polynomial-time algorithm can achieve a leading coefficient below $1/4$, even on conflict graphs of unit-weight $k$-dimensional matching instances.

\paragraph{Hardness of approximation.}
Hazan, Safra, and Schwartz proved NP-hardness of approximation within a factor of $\Omega(k/\log k)$~\cite{HSS06}.
Under ${\rm NP}\not\subseteq{\rm BPP}$, Lee, Svensson, and Thiery obtained a hardness factor of $ck$ for every fixed $0<c<1/12$~\cite{LST25}.
Under the same assumption, Minzer and Zheng showed that for each fixed $0<c<1/8$ there are sufficiently large values of $k$ for which achieving a factor of $ck$ is hard~\cite[Theorem~1.6]{MZ26}.
Using constraints of arity four, they obtained, for every fixed $0<\varepsilon_{\rm h}<1$ and every sufficiently large prime $p$, a hardness gap of at least $(1-\varepsilon_{\rm h}/2)p/2$ in dimension $4p$~\cite[Section~6.4]{MZ26}.
Given a target dimension $k$, take the largest prime $p$ at most $k/4$.
In each of the $k-4p$ new coordinate parts, give each set its own private element.
This preserves every matching, and the prime number theorem gives $4p/k\to 1$.
Thus, under the same assumption, the original randomized reduction gives a lower bound of $(1-\varepsilon_{\rm h})k/8$ for every sufficiently large $k$.
Section~\ref{sec:contributions} states the three hardness bounds obtained from our deterministic and randomized reductions.

\subsection{Main contributions}\label{sec:contributions}

\noindent\textbf{Algorithm.}
For fixed $k$, Taziki and Zenklusen obtained a $(1-1/\sqrt{3})k+O(\log k)$-approximation with leading coefficient approximately $0.42265$~\cite{TZ26}.
We deterministically round a local configuration linear program to obtain a $(1/4+\varepsilon)k+L$-approximation with $k$ as part of the input (Theorem~\ref{thm02}).
For every fixed $\varepsilon>0$, $L$ is a constant. Given the conflict graph, the algorithm uses $n^{O_\varepsilon(1)}$ exact real arithmetic operations and comparisons, with an exponent independent of $k$.

\noindent\textbf{Hardness of approximation on unweighted instances.}
Under ${\rm NP}\not\subseteq{\rm BPP}$, Lee, Svensson, and Thiery~\cite{LST25} and Minzer and Zheng~\cite{MZ26} obtained lower bounds with leading coefficients approaching $1/12$ and $1/8$, respectively.
Our three lower bounds all apply to unit-weight $k$-dimensional matching and hence to unweighted $k$-set packing.
For every fixed $0<\varepsilon_{\rm h}<1$ and every sufficiently large fixed integer $k$, our randomized reduction rules out a deterministic polynomial-time $(1-\varepsilon_{\rm h})k/4$-approximation under ${\rm NP}\ne{\rm ZPP}$ (Theorem~\ref{thm26}).
Our deterministic reduction rules out a deterministic polynomial-time $(1-\varepsilon_{\rm h})k/8$-approximation under ${\rm P}\ne{\rm NP}$ alone (Theorem~\ref{thm28}).
This attains the leading coefficient $1/8$ of Minzer and Zheng under a weaker complexity assumption.
For randomized polynomial-time algorithms, the same randomized reduction shows that under ${\rm NP}\ne{\rm RP}$ no algorithm achieves a $(1-\varepsilon_{\rm h})k/4$-approximation with probability at least $2/3$ on every input (Theorem~\ref{thm27}).

For binary-encoded rational weights, our algorithm has polynomial bit complexity. Together with Theorem~\ref{thm26}, this implies that under ${\rm NP}\ne{\rm ZPP}$ the infimum of the leading coefficients achievable in deterministic polynomial time is $1/4$ for both the weighted and unweighted problems.

\section{Algorithm}\label{sec02}

Fix $\varepsilon>0$ and let ${\varepsilon_0}$ be the largest negative integer power of $2$ that does not exceed $\min\{1/16,\varepsilon/2\}$.
The configuration size bound $L$ depends only on ${\varepsilon_0}$ and is specified in Section~\ref{sec24}.
Each enumeration considers subsets of at most $L$ vertices. The algorithm may retain several independent sets in succession within a weight block.

\begin{definition}[Conflict graph and neighborhood mass]\label{def03}
The conflict graph $G$ is a simple undirected graph.
Vertex $i$ represents the set $C_i$, and distinct vertices $i,j$ are adjacent if and only if $C_i\cap C_j\ne\emptyset$.
A subset of vertices that spans no edge is an independent set.
The closed neighborhood $N_G[i]$ of a vertex $i$ consists of $i$ and all its neighbors, and the closed neighborhood of a vertex set $H$ is $N_G[H]=\bigcup_{i\in H}N_G[i]$.
When the graph is clear, we abbreviate these neighborhoods as $N[i],N[H]$.
Since the graph is undirected, $i\in N[j]$ if and only if $j\in N[i]$, and $i\in N[i]$.
For nonnegative vertex marginals $\mu$, write $\mu(H)=\sum_{i\in H}\mu_i$ and call $\{i:\mu_i>0\}$ the positive support.
\end{definition}

Packings correspond bijectively to independent sets in the conflict graph, with the same weight.
Define the effective rank of the instance by $K=\min\{n,\max_i|C_i|\}$.
Since $n\ge1$ and $1\le |C_i|\le k$, we have $1\le K\le k$.

\begin{lemma}[Closed neighborhood bound and greedy packing for small rank]\label{lem04}
Every closed neighborhood contains at most $K$ vertices of any independent set.
Repeatedly selecting a remaining vertex of maximum weight and deleting its closed neighborhood gives a packing with approximation factor at most $K$.
\end{lemma}

For example, give the sets $\{1,2\},\{1\},\{2\}$ weights $5,3,4$, respectively.
The greedy algorithm selects $\{1,2\}$ first and deletes both singletons.
An optimal packing selects both singletons and has weight $3+4=7$.
In any packing, at most one set contains $1$ and at most one contains $2$.
In this example $K=2$, and the total weight of the optimal sets deleted in the round satisfies $7\le2\cdot5$.

\begin{proof}
Fix an independent set $H$ and a vertex $j$.
If $j\in H$, then $H\cap N[j]=\{j\}$.
If $j\notin H$, then every $i\in H\cap N[j]$ is adjacent to $j$.
The intersections $C_i\cap C_j$ are pairwise disjoint nonempty subsets of $C_j$, so there are at most $|C_j|$ of them.
The graph has at most $n$ vertices, so $|H\cap N[j]|\le K$.

Fix an optimal packing $I^\star$.
In the round that selects vertex $j$, charge to $j$ the optimal vertices first deleted in that round.
Each such vertex is still available at the start of the round.
If it had been adjacent to an earlier selection, it would already have been deleted with that vertex's closed neighborhood.
Since the greedy algorithm selects a remaining vertex of maximum weight, every vertex charged to $j$ has weight at most $w_j$.
These vertices belong to $I^\star\cap N[j]$, so there are at most $K$ of them and their total weight is at most $Kw_j$.
This also covers the case where $j$ itself belongs to $I^\star$.

Each round deletes at least the selected vertex, so eventually all vertices are deleted.
Charging each optimal vertex in the first round that deletes it counts the vertex exactly once.
Deleting the closed neighborhood after each selection ensures that the selected vertices form a packing $I_{\rm g}$.
Summing over the rounds gives
\[
{\rm OPT}=w(I^\star)\le\sum_{j\in I_{\rm g}}Kw_j=K w(I_{\rm g}).
\]
This inequality holds for arbitrary positive real weights.
Setting all weights to $1$ gives the corresponding cardinality guarantee for the unweighted problem.
\end{proof}

\noindent\textbf{Role.} Lemma~\ref{lem06} uses the closed neighborhood bound to construct a fractional comparison solution.
The greedy weight bound gives the approximation guarantee for the branch $K<L$.

The algorithm uses the input weights $w_i$.
If $n=1$, it selects the unique set $C_1$.
Assume henceforth that $n\ge 2$.
If the effective rank satisfies $K<L$, return the greedy packing of Lemma~\ref{lem04}.
If $K\ge L$, solve the following configuration LP and then process the blocks in decreasing order of weight.
If only the conflict graph is given, run both the greedy algorithm and the configuration LP rounding algorithm and return the heavier packing.
Break ties throughout by input order.

\subsection{The configuration LP and common marginals}\label{sec21}

\begin{definition}[Local configurations and common marginals]\label{def05}
In the conflict graph $G$, let $N[i]$ denote the closed neighborhood of $i$.
A \textit{local configuration} centered at vertex $i$ is an independent set satisfying $M\subseteq N[i]$ and $|M|\le L$.
The only configuration containing the center is $\{i\}$, since every other vertex of the closed neighborhood is adjacent to $i$.
If $i\notin M$, then each vertex of $M$ represents an input set intersecting $C_i$, and these input sets are pairwise disjoint.
Let $\mathcal M_i$ denote the family of all local configurations centered at this vertex.
The empty configuration $\varnothing$ selects no vertex.
A vector $\mu\ge 0$ is feasible if, for every $i$, there is a probability distribution $x_{i,\cdot}$ on $\mathcal M_i$ under which each vertex $j\in N[i]$ belongs to the selected configuration with probability $L\mu_j$.
Thus $\mu_j$ is the marginal probability of inclusion divided by $L$.
\end{definition}

There is one row for each center $i$.
The variable $x_{i,M}$ is the probability that row $i$ selects the entire configuration $M$.
Each vertex $j$ has a single fractional value $\mu_j$ shared by every row satisfying $j\in N[i]$.
The comparison value $Z$ is the optimum of the following LP.
\begin{equation}\label{eq01}
\begin{aligned}
 Z = \max\quad &\sum_j w_j\mu_j\\
 \mbox{subject to}\quad &\sum_{M\in\mathcal M_i}x_{i,M}=1
                     &&(i\in V(G)),\\
                  &\sum_{M\in\mathcal M_i:\,j\in M}x_{i,M}=L\mu_j
                     &&(i\in V(G),\ j\in N[i]),\\
                  &x_{i,M}\ge 0,\quad \mu_j\ge 0.
\end{aligned}
\end{equation}
The first family of equalities normalizes the probabilities in each row.
For a fixed center $i$, a draw produces exactly one configuration in $\mathcal M_i$, so the variables $x_{i,M}$ sum to $1$.
The sum includes $x_{i,\varnothing}$, the probability of drawing the empty configuration and selecting no vertex.

The second family of equalities specifies the inclusion probability of a vertex in different rows.
Fix $i$ and $j\in N[i]$.
The vertex $j$ may occur in several configurations.
Since a draw produces only one configuration, summing the probabilities of all configurations containing $j$ gives the probability that row $i$ selects $j$.
The right-hand side $L\mu_j$ depends only on $j$.
If $j\in N[i]\cap N[i']$, then rows $i$ and $i'$ may use different configuration distributions, but both must select $j$ with probability $L\mu_j$.

The last line requires all configuration probabilities and fractional vertex values to be nonnegative.
The objective maximizes the fractional weight $\sum_j w_j\mu_j$ over all feasible common marginals.
For a vertex set $H$, write $\mu(H)=\sum_{j\in H}\mu_j$.
Fix $i$ and sum the second family of constraints over $j\in N[i]$.
Exchanging the two finite sums gives
\[
L\mu(N[i])
=\sum_{j\in N[i]}\sum_{\substack{M\in\mathcal M_i\\j\in M}}x_{i,M}
=\sum_{M\in\mathcal M_i}|M|x_{i,M}
\le L\sum_{M\in\mathcal M_i}x_{i,M}=L.
\]
The third expression is the expected configuration size in row $i$.
Thus every feasible marginal vector satisfies $\mu(N[i])\le 1$.

\begin{lemma}[Lower bound on the optimum of the configuration LP]\label{lem06}
If $K\ge L$, then the optimal value of LP~\eqref{eq01} satisfies $Z\ge {\rm OPT}/K$.
\end{lemma}
\begin{proof}
\textit{Constructing a feasible solution.}
Fix an optimal packing $I^\star$.
For $j\in I^\star$, set $\mu_j=1/K$, and for $j\notin I^\star$, set $\mu_j=0$.
Fix a center $i$ and let $n_i^\star=|I^\star\cap N[i]|$.
Lemma~\ref{lem04} gives $n_i^\star\le K$.
In input order, place the vertices of $I^\star\cap N[i]$ in distinct positions and add $K-n_i^\star$ empty positions.
Label all positions, choose $L$ of them uniformly without replacement, and let $M$ be the set of vertices in the chosen positions.
Since $M\subseteq I^\star\cap N[i]$, the set $M$ is independent, lies in $N[i]$, and has size at most $L$.
It therefore belongs to $\mathcal M_i$.
To obtain a given $M\subseteq I^\star\cap N[i]$, we must choose the positions of all its members, and the other $L-|M|$ chosen positions must be empty.
These empty positions can be chosen arbitrarily from the $K-n_i^\star$ available.
Thus the probability that row $i$ selects configuration $M$ is
\[
x_{i,M}=
\begin{cases}
\displaystyle\binom{K-n_i^\star}{L-|M|}\bigg/\binom KL, & M\subseteq I^\star\cap N[i],\\[4pt]
0, & \mbox{otherwise},
\end{cases}
\]
We take a binomial coefficient to be zero if its lower index is negative or exceeds its upper index.
Since $L\le K$, the denominator is positive.

\textit{Checking normalization and the marginal constraints.}
There are $\binom KL$ equally likely choices of $L$ positions, each yielding exactly one configuration.
Grouping the choices by the number of occupied positions selected gives
\[
\sum_{M\in\mathcal M_i}x_{i,M}
=\frac 1{\binom KL}\sum_{j=0}^{\min(n_i^\star,L)}\binom{n_i^\star}j\binom{K-n_i^\star}{L-j}
=\frac{\binom KL}{\binom KL}=1.
\]
If $j\in I^\star\cap N[i]$, then after choosing the position of $j$ we may choose the remaining $L-1$ positions from any of the other $K-1$ positions.
It follows that
\[
\sum_{\substack{M\in\mathcal M_i\\j\in M}}x_{i,M}
=\frac{\binom{K-1}{L-1}}{\binom KL}
=\frac{(K-1)!}{(L-1)!(K-L)!}\frac{L!(K-L)!}{K!}
=\frac LK=L\mu_j.
\]
If $j\in N[i]\setminus I^\star$, then no position contains $j$, so the same sum equals $0=L\mu_j$.
All $x_{i,M}$ and $\mu_j$ are nonnegative, which verifies every LP constraint.
By optimality,
\[
Z\ge\sum_j w_j\mu_j=\sum_{j\in I^\star}\frac{w_j}K=\frac{w(I^\star)}K=\frac{{\rm OPT}}K.\qedhere
\]
\end{proof}
\textbf{Role.}
Lemma~\ref{lem06} relates the unknown optimal packing weight to a computable fractional objective.
The construction uses $I^\star$ to prove the lower bound.
The algorithm only needs to solve LP~\eqref{eq01} on the input instance.

\begin{lemma}[Downward closure of the feasible marginals]\label{lem07}
If $(\mu,x)$ is feasible for LP~\eqref{eq01} and $0\le\mu'_j\le\mu_j$ holds for every vertex $j$, then there are configuration distributions $x'$ for which $(\mu',x')$ is feasible.
Given rational $x$ and $\mu'$, one can construct such an $x'$ in deterministic polynomial time.
\end{lemma}
\begin{proof}
Fix distributions $x$ realizing $\mu$.
If only $x$ is given, the marginal equation in the row centered at $j$ gives $\mu_j=x_{j,\{j\}}/L$, since $\{j\}$ is the only configuration in that row containing the center.
If $\mu_j>0$, set $\pi_j=\mu'_j/\mu_j$.
If $\mu_j=0$, then $\mu'_j=0$, and we set $\pi_j=0$.
In both cases, $0\le\pi_j\le 1$ and $\mu_j\pi_j=\mu'_j$.
Fix row $i$, draw a configuration $M$ according to $x_{i,\cdot}$, and independently draw a threshold uniformly from $[0,1)$.
Use a single threshold for the whole configuration and keep precisely the vertices whose $\pi_j$ exceeds it, obtaining $M^\prime$.
Since $M'\subseteq M$, the resulting $M'$ still belongs to $\mathcal M_i$.
For $M_0\in\mathcal M_i$, set $x'_{i,M_0}=\Pr(M'=M_0)$.
These probabilities are nonnegative and sum to $1$.
Fix $j\in N[i]$.
Sum the probabilities of the new configurations containing $j$.
The threshold is independent of $M$, so for each configuration containing $j$, it lies in $[0,\pi_j)$ with probability $\pi_j$.
Hence
\[
\sum_{\substack{M_0\in\mathcal M_i\\j\in M_0}}x'_{i,M_0}
=\Pr(j\in M')=\Pr(j\in M)\pi_j=(L\mu_j)\pi_j=L\mu'_j.
\]
Every row containing $j$ realizes the same inclusion probability $L\mu'_j$, so $(\mu',x')$ satisfies LP~\eqref{eq01}.

To construct the probability table deterministically, for each configuration with $x_{i,M}>0$, sort $0,1$ and the values $\pi_j$ for $j\in M$, and remove duplicates.
Let $\pi_-$ and $\pi_+$ be two consecutive endpoints in the sorted list.
Throughout $[\pi_-,\pi_+)$, the retained set is $M_0=\{j\in M:\pi_j>\pi_-\}$.
Add $x_{i,M}(\pi_+-\pi_-)$ to $x'_{i,M_0}$ to account for the probability of drawing $M$ and a threshold in this interval.
These half-open intervals partition $[0,1)$, so summing over all configurations and intervals gives precisely the distribution $x'$ defined above.
Each configuration gives at most $|M|+1$ intervals.
Both the number of sorting operations and the number of rational terms are polynomial in the input length.
Each term is obtained from the input rationals by a constant number of multiplications, divisions, and subtractions, so its numerator and denominator have polynomial bit length.
When adding terms, the product of their denominators is a common denominator whose bit length is at most the sum of the denominator bit lengths.
Thus sorting, computing interval lengths, and summing exactly require polynomially many bit operations.
\end{proof}
\textbf{Role.}
Rounding may shrink coordinates with negative partial derivatives or set every coordinate in a closed neighborhood to zero.
Lemma~\ref{lem07} ensures that after each update the marginals can still be realized by local configurations.
This allows us to construct candidate independent sets in the current positive support.

\begin{lemma}[Polynomial-time solution of the configuration LP]\label{lem08}
For fixed ${\varepsilon_0}$, a deterministic algorithm can find a rational optimal solution $(\mu^0,x^0)$ to LP~\eqref{eq01}, satisfying $\sum_jw_j\mu_j^0=Z$, in $(n+1)^{O_\varepsilon(1)}$ arithmetic operations and comparisons.
The total encoding length of the coordinates of the solution is $(n+1)^{O_\varepsilon(1)}$, even when the objective coefficients $w_j$ are arbitrary positive real numbers.
For rational input weights, the LP can also be solved using a number of bit operations polynomial in the input encoding length.
\end{lemma}
\begin{proof}
\textit{Formulating the LP.}
Obtain the adjacency lists of all vertices from the given conflict graph or by making at most $\binom n2$ intersection queries.
For each center $i$, enumerate all subsets of $N[i]$ of size at most $L$.
The number of candidates satisfies
\[
\sum_{r=0}^{\min(|N[i]|,L)}\binom{|N[i]|}r
\le\sum_{r=0}^{\min(n,L)}n^r\le (L+1)n^L.
\]
Testing at most $\binom L2$ pairs of distinct vertices in each subset and keeping the subsets that span no edges gives $\mathcal M_i$, including the empty configuration.
The total number of variables is therefore $n+\sum_i|\mathcal M_i|\le n+n(L+1)n^L$.
The number of equalities is $n+\sum_i|N[i]|=2n+2|E(G)|$, since each vertex belongs to its own closed neighborhood and each edge contributes once in each direction.
Each variable also has a nonnegativity constraint.
Moving all variables to the left in the equality form of~\eqref{eq01} gives coefficients in $\{0,1,-L\}$ and right-hand sides in $\{0,1\}$.
Each objective coefficient is either zero or an input weight.
For fixed ${\varepsilon_0}$, the bound $L$ is constant, so the binary encoding length of the constraint matrix is $(n+1)^{O_\varepsilon(1)}$.

\textit{Feasibility, boundedness, and solution.}
The feasible region is nonempty.
In each row, select the empty configuration with probability one and set $\mu_j=0$ for every vertex.
Since the probabilities in each row are nonnegative and sum to $1$, we have $0\le x_{i,M}\le 1$.
The marginal equality in the row centered at $i=j$ gives $0\le L\mu_j\le\sum_{M\in\mathcal M_j}x_{j,M}=1$, so $0\le\mu_j\le 1/L$.
Finitely many linear equalities and weak inequalities define the feasible region, so it is closed.
The coordinate bounds above show that it is bounded.
The linear objective therefore attains its maximum.
The result of Adler and Beling applies to standard-form LPs with an integer constraint matrix and arbitrary real objective coefficients.
The number of arithmetic operations and comparisons needed to solve such an LP is polynomial in the dimensions and the encoding length of its matrix~\cite[Section~4, Theorems~4.1 and~4.2]{AB92}.
Deleting redundant equalities in~\eqref{eq01} gives a matrix of full row rank.
Since the system is feasible, the right-hand sides of the deleted rows satisfy the same linear relations.
The retained rows are integer rows of the original matrix.
Negating the objective to obtain a minimization problem and applying these theorems gives an optimum within the stated operation bound.

We can move to an optimal vertex to obtain rational coordinates whose encoding length is independent of the weights.
If the columns corresponding to the positive coordinates of an optimal solution are linearly dependent, use elimination to find a nonzero kernel vector supported on these coordinates.
A small step in either direction is feasible, so the objective is constant along this direction by optimality.
Choose the sign that decreases at least one positive coordinate and move until the first coordinate reaches zero, obtaining an optimum with smaller support.
After at most as many repetitions as there are variables, the columns corresponding to the remaining positive coordinates are linearly independent.
Select the same number of independent rows of this column submatrix and solve the resulting integer linear system.
If the system has order $n_{\rm LP}$, its coefficients have absolute value at most $L$ and its right-hand sides are $0,1$.
By the determinant expansion, the numerators and denominators have absolute value at most $n_{\rm LP}!\,L^{n_{\rm LP}}$.
Thus all coordinates of the solution occupy $(n+1)^{O_\varepsilon(1)}$ bits in total, and $\sum_j w_j\mu_j^0=Z$.
The eliminations and steps along kernel vectors also take a number of operations polynomial in the matrix dimensions.
For rational objective coefficients given in binary, one can instead apply a polynomial-time algorithm for rational LPs~\cite[Theorem~13.4]{Sch86}.
\end{proof}
\textbf{Role.}
Lemma~\ref{lem08} provides the starting point for rounding.
The global comparison value is $Z=\sum_jw_j\mu_j^0$.
If $K\ge L$, then Lemma~\ref{lem06} gives $Z\ge{\rm OPT}/K$.
All blocks start from the same $\mu^0$.
Each block computes its own initial comparison value from the vertices that survive until that block is processed.

\subsection{Weight groups and weight blocks}\label{sec22}

\begin{definition}[Weight groups and weight blocks]\label{def09}
In each period, retain $n_+$ layers and skip $n_-$ layers, where $n_-=\lceil\log_2(64/{\varepsilon_0})\rceil$ and $n_+=\lceil64n_-/{\varepsilon_0}\rceil$.
Let $\rho_w=2^{n_++1}$ be a common upper bound on the weight ratio within a block.
Sort the vertices in nondecreasing order of weight.
Split the sequence between consecutive weights whenever the larger is more than $2^{n_-}$ times the smaller.
Each resulting maximal contiguous segment is a weight group.
In each group, start from its minimum weight $w_{\min}$ and assign all vertices satisfying
\[
w_{\min}2^r\le w_i<w_{\min}2^{r+1}
\]
to weight layer $r$ of the group.
Enumerate $n_++n_-$ shifts independently for each group.
In each period, retain $n_+$ consecutive layers and skip the next $n_-$ layers, then repeat the pattern.
The vertices of the group in each run of $n_+$ retained layers form a weight block.
Process only nonempty weight blocks.
\end{definition}

Grouping makes the number of operations needed to locate the weight layers independent of the weight ratio.
Within a group, the ratio of any two consecutive weights is at most $2^{n_-}$.
Thus the maximum weight in a group of $n_{\rm g}$ vertices is at most $w_{\min}2^{n_-(n_{\rm g}-1)}$, and the indices of its nonempty layers lie between $0$ and $n_-(n_{\rm g}-1)$.
We can locate these layers by repeatedly doubling $w_{\min}$ and comparing the results with the sorted weights.
This procedure requires no logarithms of the input weights.
Over all groups, it takes $O(n_-n+n)$ doublings and comparisons.

Once the shifts are fixed, number the nonempty weight blocks in decreasing order of weight and process them in that order.
Each input vertex belongs to at most one block, so there are at most $n$ nonempty blocks.
Suppose the current block starts at layer $r$ of its group.
After a shift, the block may start before layer $0$, by at most $n_+-1$ layers.
Let $\underline w=w_{\min}2^r$ be the lower weight bound for this block.
The input weight of every vertex in the block satisfies
\[
\underline w\le w_i<2^{n_+}\underline w\le \rho_w\underline w.
\]
For example, if the group starts at $1$ and the block begins at layer $4$, its lower endpoint is $2^4=16$.
A vertex of weight $20$ retains its input weight $20$ in all computations.
For any starting point, the same constant $\rho_w$ bounds the weight ratio within a block, and $\underline w$ records its lower endpoint.

Skipping layers bounds the loss from deletions across blocks.
If the current block starts at layer $r$, then every layer in a later block of the same group has index at most $r-n_--1$.
Thus a vertex $v$ of the current block and a vertex $j$ of a later block in the group satisfy $w_j<w_{\min}2^{r-n_-}\le 2^{-n_-}w_v$.
If the vertices belong to different groups, the split between groups directly gives $w_j<2^{-n_-}w_v$.
Once an earlier block selects $v$, this gap lets us charge the loss from each neighbor deleted by $v$ in a later block to $v$.
If the retained layers of adjacent blocks met without a gap, weights on the two sides of the boundary could be arbitrarily close.

Fix a group.
Each layer of this group is skipped in exactly $n_-$ of the $n_++n_-$ shifts.
Hence summing $w_i\mu_i^0$ over the skipped vertices in the group and then averaging over shifts gives $n_-/(n_++n_-)$ times the total fractional weight of the group.
For each group the algorithm chooses a shift that maximizes its retained fractional weight.
Summed over all groups, the contribution of the skipped layers is at most $n_-Z/(n_++n_-)$.
These comparisons need only include the vertices of positive initial marginal in the retained layers.
After choosing the shifts, the algorithm processes the nonempty blocks from heaviest to lightest.
Lemma~\ref{lem23} accounts separately for the losses from skipped layers and from deletions across blocks.
After finishing the current block, delete from later blocks all vertices adjacent to a vertex selected in the current block.
At the start of block $t$, let $V_t$ consist of those vertices of the block that have positive initial marginal and have survived deletion by heavier blocks.
Write $Z_t=\sum_{i\in V_t}w_i\mu_i^0$ for their fractional weight.
The single-block algorithm runs on the induced subgraph $G[V_t]$, which retains all edges of $G$ with both ends in $V_t$.
For each $i\in V_t$, its closed neighborhood within the block is $N_{G[V_t]}[i]=N_G[i]\cap V_t$.
In row $i$, replace every configuration $M$ by $M\cap V_t$ and add the probabilities of identical configurations.
The resulting sets are still independent in $G[V_t]$.
For each $j\in N_G[i]\cap V_t$, the events $j\in M\cap V_t$ and $j\in M$ coincide, so its inclusion probability remains $L\mu_j^0$.
A vertex subsequently deleted within this block has marginal zero in all neighborhood sums for the block.

\subsection{Rounding a single weight block}\label{sec23}

Fix the current block.
Its vertices retain their input indices $i\in\{1,\ldots,n\}$.
All vertex sums below range over $V_t$, and $N[i]$ denotes $N_G[i]\cap V_t$.
For $H\subseteq V_t$, write $N[H]=\bigcup_{i\in H}N[i]$ and $w(H)=\sum_{i\in H}w_i$.
The positive-part operator $[\,\cdot\,]_+$ takes the maximum of its real argument and $0$.

\begin{definition}[Rounding state and potential]\label{def10}
A rounding state consists of the independent set $I_{\rm k}$ retained so far in the current block, the remaining feasible marginals $\mu$ supported outside $N[I_{\rm k}]$, and an offset $0<\alpha\le {\varepsilon_0}/64$.
Define
\begin{equation}\label{eq02}
\begin{aligned}
D_i&=\mu(N[i]), & \widehat D_i&=D_i+\alpha, & \widetilde w_i&=w_i/\widehat D_i^2,\\
F_i&=w_i\mu_i/\widehat D_i, & F&=\sum_{i\in V_t}F_i.
\end{aligned}
\end{equation}
Initially set $I_{\rm k}=\varnothing$ and $\alpha={\varepsilon_0}/64$, and take $\mu$ to be the restriction of the global marginals $\mu^0$ to the surviving vertices of the block.
Let $F_0$ denote the total potential $F$ at the start of the block.
\end{definition}
For the current block, compute the closed neighborhood mass $D_i$, denominator $\widehat D_i$, and effective weight $\widetilde w_i$ from the current marginals within the block.
On the first iteration, the current fractional values are $\mu_i=\mu_i^0$ for $i\in V_t$.
Later updates may shrink these coordinates or set them to zero.
At the start of each iteration, let $V_t^+=\{i\in V_t:\mu_i>0\}$ be the current positive support.
Keep the initial value $F_0$ fixed throughout the iterations.
If $F_0=0$, then the block has no positive fractional coordinate because $w_i>0$ and $\widehat D_i>0$.
Set $I_t=\varnothing$ and proceed to the next block.
Let $\rho_{\rm d}=4-{\varepsilon_0}/8$ and $\rho_{\rm s}=4-{\varepsilon_0}/4$.
The goal for this block is to obtain weight at least $\rho_{\rm s}F_0$.
At each state compute
\begin{equation}\label{eq03}
\partial_i=\widetilde w_i \widehat D_i-\sum_{j\in N[i]}\widetilde w_j\mu_j,\qquad
F_{\alpha}=\alpha\sum_i \widetilde w_i\mu_i,\qquad F_-=\sum_i\mu_i[-\partial_i]_+.
\end{equation}
Here $\partial_i$ is the partial derivative of $F$ with respect to $\mu_i$, and $F_{\alpha}$ is the offset term in the potential.
For a vertex set $H$ considered for deletion, compute
\begin{equation}\label{eq04}
\mathcal D(H)=\sum_{i\in H}\mu_i \partial_i
+\sum_{i\in H}\sum_{j\in N[i]\cap H}\widetilde w_i\mu_i\mu_j.
\end{equation}
The second sum counts ordered pairs, including the diagonal terms.

In each iteration execute the first applicable step in the order below.
After an update, recompute the tests using the new $\mu,\alpha$ and the same initial value $F_0$.
We specify the thresholds $\tau,\eta$ below.
\begin{enumerate}[leftmargin=2.4em,itemsep=2pt,topsep=0pt,parsep=0pt]
\item \textbf{Finish the block.} If $w(I_{\rm k})+F\ge \rho_{\rm s}F_0$, use the weighted deletion procedure below to extract an independent set $I$ and return $I_t=I_{\rm k}\cup I$.
\item \textbf{Reduce the offset.} If $F_{\alpha}>\tau F$, replace $\alpha$ by $\alpha/2$.
\item \textbf{Shrink the coordinates with negative partial derivatives.} Let $\Lambda=1+\lceil\log_2(4\rho_w/\alpha^2)\rceil$.
If $F_->\eta^2F/(16\Lambda)$, let $\beta$ be the largest element of $1,1/2,1/4,\ldots$ that is at most $F_-/(4F)$.
For every $i$ satisfying $\partial_i<0$, replace $\mu_i$ by $(1-\beta)\mu_i$.
\item \textbf{Retain an independent set.} Enumerate the nonempty independent sets with $A\subseteq V_t^+$ and $|A|\le L$.
Select one such set $A$ satisfying $w(A)>\rho_{\rm d}\,\mathcal D(N[A])$, add it to $I_{\rm k}$, and set $\mu_i=0$ for all $i\in N[A]$.
\end{enumerate}
\par\smallskip
\noindent\textbf{Weighted deletion in step 1.}
Set $I=\varnothing$ and $V_t'=V_t^+$.
For each $i\in V_t'$, use its potential at offset zero as its extraction cost.
Compute $F_i^{\rm e}=w_i\mu_i/D_i$ from the current marginals and keep this cost fixed during extraction.
While $V_t'\ne\varnothing$, scan $V_t'$ in input order for the first vertex $v$ satisfying $w_v\ge\sum_{i\in N[v]\cap V_t'}F_i^{\rm e}$, add $v$ to $I$, and delete $N[v]\cap V_t'$ from $V_t'$.
When $V_t'=\varnothing$, return $I$.
Lemma~\ref{lem11} shows that a suitable vertex exists in every round and that $w(I)\ge F$.

After step $2$, $3$, or $4$, start the next iteration.
Step $4$ selects the first candidate in the enumeration that meets the test.
Lemmas~\ref{lem20} and~\ref{lem21} guarantee its existence.
After finishing the block, add its output $I_t$ to the overall packing and delete from later blocks the vertices in conflict with $I_t$.
After processing all weight blocks, return the union of their outputs.

\subsection{Choice of constants}\label{sec24}

The parameter $\eta$ controls differences between the effective weights $\widetilde w_i$ of adjacent vertices in a prepared state, and $\xi$ controls the error from local sampling.
Set
\[
\eta=\frac {\varepsilon_0}{2^{20}\rho_w^2},\quad \xi=\frac {\varepsilon_0}{2^{20}},\quad
\Gamma=2+\lceil\log_2 \rho_w\rceil+\lceil\log_2(1/\eta)\rceil,\quad
\tau=\frac{\eta^2}{1024\Gamma}.
\]
The parameter $\Gamma$ bounds both $\ln \rho_w$ and $\ln(1/\eta)$.
The upper bound $n_{\alpha}$ on the number of halvings determines a lower bound on $\alpha$.
The remaining constants determine the sampling scales used in Lemmas~\ref{lem17} and~\ref{lem18}.
Let
\[
\begin{gathered}
n_{\alpha}=1+\lceil 2^{12}/(\tau {\varepsilon_0})\rceil,\quad
\alpha_{\min}=({\varepsilon_0}/64)2^{-n_{\alpha}-1},\quad \nu=\xi/(1024\rho_w),\\
\xi_s=\xi/(1024\rho_w^3),\qquad n_s=\lceil1024\rho_w^3/\xi\rceil.
\end{gathered}
\]
Use $\xi_s$ and $n_s$ as the lower and upper thresholds for the expected number of hits, respectively.
There are $n_s$ candidate sampling scales, denoted by $s_1,\ldots,s_{n_s}$.
Set $s_1=n_s$ and, for $1\le r<n_s$, take
\[
s_{r+1}=1+\left\lceil 2n_ss_r/\xi_s\right\rceil .
\]
Finally, let $L=\lceil 1024\rho_ws_{n_s}/(\nu\alpha_{\min}\xi)\rceil$.
For every candidate sampling scale $s\in\{s_1,\ldots,s_{n_s}\}$, we have $\rho_ws/(\nu L\alpha_{\min})\le\xi/1024$.
Lemma~\ref{lem17} uses this inequality to bound the weight lost by discarding small configurations.

All parameters can be fixed before the instance is read.
\subsection{Rounding strategy}

If $K < L$, then Lemma~\ref{lem04} gives a $K$-approximate greedy packing.
Consider now the case $K \ge L$.
By drawing $L$ positions uniformly from $K$ positions in each closed neighborhood, Lemma~\ref{lem06} gives the lower bound $Z \ge {\rm OPT}/K$ on the optimal value of the configuration LP~\eqref{eq01}.
Thus, to obtain an approximation factor of $K/(4-\varepsilon_0)$, it suffices to construct from an optimal fractional solution a packing of weight at least $(4-\varepsilon_0)Z$.

The algorithm processes the weight blocks from heaviest to lightest and uses the potential $F$ of Definition~\ref{def10} to measure the remaining fractional solution within each block.
If the weight of a small independent set is enough to offset the loss in potential from deleting its closed neighborhood, the algorithm retains the set.
The main term in the potential loss comes from the cost of deleting two vertices together.
To estimate this term, the proof samples vertices from local configurations, using the same number of draws for every center.
Fix the current state, a center, and a nonempty configuration $M$ at that center.
For a vertex $u$, let $N_2[u]$ consist of the vertices in its closed neighborhood $N[u]$ whose effective weights lie between $\widetilde w_u/2$ and $2\widetilde w_u$.
Call these vertices the good neighbors of $u$.
A uniformly random vertex of $M$ belongs to $N_2[u]$ with probability $\Pr_M(N_2[u])=|M\cap N_2[u]|/|M|$.
With $s$ independent draws, the expected number of hits is $s\Pr_M(N_2[u])$.
When $\xi_s<s\Pr_M(N_2[u])<n_s$, Lemma~\ref{lem18} averages the cost over $n_s$ predetermined sampling scales.
The intervals $(\xi_s/s,n_s/s)$ for these scales are pairwise disjoint, so for a fixed configuration and endpoint, $\Pr_M(N_2[u])$ lies in the intermediate interval for at most one scale.
The probability of hitting $u$ through a good neighbor is at most $s\Pr_M(N_2[u])$, and the factor $|M|/s$ in the candidate's coefficient in the cost sum cancels $s$.
Including the small configurations discarded at a given scale can only increase this nonnegative upper bound.
After summing over all centers, configurations, and pairs of endpoints, the total cost over all scales has an upper bound independent of the number of scales.
Thus there is a single scale for the entire state at which the intermediate interval contributes at most $1/n_s$ times this bound.

Lemma~\ref{lem18} also controls the cost of two distinct draws hitting the two endpoints separately.
The remaining main term comes from a single sampled vertex $i$ hitting the two endpoints $u,v$ together.
Lemma~\ref{lem19} first bounds the terms in which the center $j$ lies in the closed neighborhood of either endpoint.
In the remaining terms, $u$ lies in the closed neighborhood of $v$ within the block, $j$ lies outside that neighborhood, and the two vertices $u,j$ are good neighbors of $i$.
Fix $i,v$.
For $H \subseteq N_2[i]$, write $\widetilde\mu(H) = \sum_{i'\in H}\widetilde w_{i'}\mu_{i'}$ for the weighted mass of $H$.
The sum over $u,j$ is at most the product of the weighted masses of $N_2[i]\cap N[v]$ and $N_2[i]\setminus N[v]$.
These sets are complementary within the good neighborhood, so the arithmetic--geometric mean inequality gives
\[
\widetilde\mu(N_2[i]\cap N[v])\,\widetilde\mu(N_2[i]\setminus N[v])
\le \frac {\widetilde\mu(N_2[i])^2}4.
\]
After summing over $i,v$, Lemma~\ref{lem19} bounds the cost of simultaneously deleting good-neighbor pairs by $B/4+19\rho_w^2\mathcal E_w+\xi F$, where $B$ is the intensity-weighted gain of the same candidates.
Preparation controls the variation $\mathcal E_w$ in effective weights, and the choice of sampling scale controls the remaining sampling error.
Lemma~\ref{lem20} subtracts the potential loss multiplied by a factor slightly below $4$.
The gain left by the main term then exceeds the total error.
At least one candidate therefore has enough weight to cover the potential loss, and the algorithm finds one by enumeration.
\section{Analysis}\label{sec03}
\subsection{Extracting weight from the residual support and controlling the partial derivatives}
\begin{lemma}[Guarantee for weighted deletion]\label{lem11}
In any rounding state of the current block, the weighted deletion procedure in Section~\ref{sec23} deterministically returns an independent set $I$ in the residual support satisfying $w(I)\ge {F}$ such that ${I_{\rm k}}\cup I$ is independent.
The procedure uses a polynomial number of arithmetic operations and comparisons.
\end{lemma}
\begin{proof}
Fix a rounding state and let $V_t^+=\{i\in V_t:\mu_i>0\}$ be its residual support, the set of vertices with positive current marginal.
If $V_t^+=\varnothing$, then ${F}=0$ and the empty set returned by the algorithm satisfies the claim.
Assume henceforth that $V_t^+\ne\varnothing$.
For each $i\in V_t^+$, its closed neighborhood contains $i$, so $D_i=\mu(N[i])\ge\mu_i>0$ and the cost ${F_i^{\rm e}}$ used by the algorithm is well defined.
Since ${\widehat D_i}=D_i+\alpha\ge D_i$, the initial total cost satisfies
\[
\sum_{i\in V_t^+}{F_i^{\rm e}}
=\sum_{i\in V_t^+}\frac{w_i\mu_i}{D_i}
\ge\sum_{i\in V_t^+}\frac{w_i\mu_i}{D_i+\alpha}={F}.
\]
We first show that every nonempty remaining set $V_t'$ contains a vertex that meets the selection criterion.
For each $v\in V_t'$, use $\mu_v$ to weight the cost of $N[v]\cap V_t'$.
Since $i\in N[v]$ if and only if $v\in N[i]$, reversing the order of summation gives
\[
\begin{aligned}
\sum_{v\in V_t'}\mu_v\sum_{i\in N[v]\cap V_t'}{F_i^{\rm e}}
 &=\sum_{i\in V_t'}{F_i^{\rm e}}\sum_{v\in N[i]\cap V_t'}\mu_v\\
 &=\sum_{i\in V_t'}{F_i^{\rm e}}\,\mu(N[i]\cap V_t')\\
 &\le\sum_{i\in V_t'}{F_i^{\rm e}}D_i
  =\sum_{i\in V_t'}w_i\mu_i .
\end{aligned}
\]
Here $D_i$ is the closed-neighborhood mass at the start of extraction.
In each round, $V_t'$ is a subset of $V_t^+$, so $\mu(N[i]\cap V_t')\le D_i$, and ${F_i^{\rm e}}D_i=w_i\mu_i$ holds throughout extraction.
If every $v\in V_t'$ satisfied $w_v<\sum_{i\in N[v]\cap V_t'}{F_i^{\rm e}}$, multiplying by $\mu_v>0$ and summing over $v$ would give a strict inequality contradicting the preceding bound.
Thus a vertex can be selected in every round in which $V_t'$ is nonempty.

The round that selects $v$ deletes $N[v]\cap V_t'$, which contains $v$ itself, so extraction terminates after at most $|V_t^+|$ rounds.
By the selection criterion, $w_v$ is at least the total cost of the vertices deleted in that round.
The sets of vertices deleted in successive rounds partition $V_t^+$, so each vertex cost is counted exactly once.
Hence
\[
w(I)=\sum_{v\in I}w_v\ge\sum_{i\in V_t^+}{F_i^{\rm e}}\ge F.
\]
When $v$ is selected, all its remaining neighbors are deleted, so $I$ is independent.
The definition of a rounding state also gives $V_t^+\cap N[{I_{\rm k}}]=\varnothing$, so ${I_{\rm k}}\cup I$ is independent.
Each round checks at most $|V_t|$ vertices and sums at most $|V_t|$ terms per check.
Thus the number of arithmetic operations and comparisons is polynomial.
For rational weights encoded in binary, Lemma~\ref{lem21} bounds the bit lengths of these quantities.
\end{proof}

\noindent\textbf{Role.} The stopping criterion in Step~$1$ is $w({I_{\rm k}})+{F}\ge {\rho_{\rm s}}{F_0}$.
By Lemma~\ref{lem11}, the output $I_t={I_{\rm k}}\cup I$ has weight $w(I_t)=w({I_{\rm k}})+w(I)\ge w({I_{\rm k}})+{F}\ge {\rho_{\rm s}}{F_0}$.
In the following analysis we fix a weight block and take all closed neighborhoods in $G[V_t]$.
\begin{definition}[Prepared states and good neighbors]\label{def12}
If ${F_{\alpha}}\le{\tau} {F}$ and ${F_-}\le\eta^2{F}/(16{\Lambda})$, the current state is called a prepared state.
For each vertex $i$, let $N_2[i]=\{j\in N[i]:\widetilde w_i/2\le \widetilde w_j\le 2\widetilde w_i\}$.
The vertices in $N_2[i]$ are the good neighbors of $i$, including $i$ itself.
Let ${\mathcal E_w}=\sum_{\{i,j\}\in {E}(G[{V_t}])}\mu_i\mu_j|\widetilde w_i-\widetilde w_j|$,
where each unordered edge between distinct vertices is counted once.
\end{definition}
The two inequalities in the definition correspond to the tests for reducing $\alpha$ and for shrinking the coordinates with negative partial derivatives.
The algorithm attempts to retain an independent set only when it has yet to stop and both quantities are at most their respective thresholds.
The quantity ${\mathcal E_w}$ sums the differences in effective weight $\widetilde w_i$ across conflict edges, weighting each edge by the product of the current fractional values at its endpoints.

\begin{lemma}[Potential increase from halving the offset]\label{lem13}
In a rounding state, fix the marginal $\mu$ and reduce the offset from $\alpha$ to $\alpha/2$.
Then ${F}$ increases by at least ${F_{\alpha}}/2$, where ${F_{\alpha}}$ is evaluated before the update.
\end{lemma}
\begin{proof}
With $\mu$ fixed, each neighborhood mass $D_i$ and each numerator $w_i\mu_i$ remains unchanged.
The new denominator is $D_i+\alpha/2={\widehat D_i}-\alpha/2>0$.
The increase in the term indexed by $i$ is
\[
\frac {w_i\mu_i}{{\widehat D_i}-\alpha/2}-\frac {w_i\mu_i}{\widehat D_i}
={F_i}\frac{\alpha/2}{{\widehat D_i}-\alpha/2}
\ge {F_i}\frac {\alpha}{2{\widehat D_i}}=\frac {\alpha \widetilde w_i\mu_i}2 .
\]
Summing over $i$ gives a total increase in ${F}$ of at least $\frac 12\alpha\sum_i \widetilde w_i\mu_i={F_{\alpha}}/2$.
\end{proof}
\noindent\textbf{Role.}
Step~$2$ is triggered only when ${F_{\alpha}}>{\tau} {F}$, so each halving increases the potential by more than ${\tau} {F}/2$.
Lemma~\ref{lem21} uses this lower bound to limit the number of halvings and hence keep $\alpha$ sufficiently large.

\begin{lemma}[Potential increase from shrinking coordinates with negative partial derivatives]\label{lem14}
In any rounding state, $\partial_i=\partial {F}/\partial\mu_i$ and
\[
\sum_i\mu_i\partial_i={F_{\alpha}},\qquad \sum_i\mu_i[\partial_i]_+={F_{\alpha}}+{F_-},\qquad 0\le {F_-}\le {F}.
\]
If Step~$3$ is triggered, use its prescribed step size $\beta$ to shrink all coordinates with $\partial_i<0$ simultaneously.
Then ${F}$ increases by at least ${F_-}^2/(16{F})$.
\end{lemma}
\begin{proof}
\textbf{Computing the current partial derivatives.}
Fix $\alpha$ and all coordinates except $\mu_i$.
The neighborhood mass depends linearly on $\mu_i$, and $\partial {\widehat D_j}/\partial\mu_i=\mathbf 1\{i\in N[j]\}$.
The quotient rule gives
\[
\frac {\partial {F_j}}{\partial\mu_i}
=\frac {w_j\mathbf 1\{i=j\}}{\widehat D_j}-\frac {w_j\mu_j\mathbf 1\{i\in N[j]\}}{{\widehat D_j}^2}.
\]
Thus $\partial_i=\partial {F}/\partial\mu_i$ is the instantaneous rate of change along coordinate $i$ at the current state.
Summing over $j$ and using $i\in N[j]\Longleftrightarrow j\in N[i]$, $w_i/{\widehat D_i}=\widetilde w_i{\widehat D_i}$, and ${\widehat D_i}=\alpha+\sum_{j\in N[i]}\mu_j$ gives
\[
\partial_i=\widetilde w_i{\widehat D_i}-\sum_{j\in N[i]}\widetilde w_j\mu_j
=\alpha \widetilde w_i+\sum_{j\in N[i]}\mu_j(\widetilde w_i-\widetilde w_j).
\]
Multiply by $\mu_i$ and sum over $i$.
The diagonal terms vanish, and the contributions of the two orientations of each unordered edge sum to $\mu_i\mu_j[(\widetilde w_i-\widetilde w_j)+(\widetilde w_j-\widetilde w_i)]=0$.
Since $\partial_i=[\partial_i]_+-[-\partial_i]_+$, we obtain
\[
\sum_i\mu_i \partial_i=\alpha\sum_i \widetilde w_i\mu_i={F_{\alpha}},\qquad
\sum_i\mu_i[\partial_i]_+={F_{\alpha}}+\sum_i\mu_i[-\partial_i]_+={F_{\alpha}}+{F_-}.
\]

\textbf{Shrinking the coordinates with negative partial derivatives.}
At the current state, define
\[
r_i=\mathbf 1\{\partial_i<0\},\qquad {\bar r_i}=\widehat D_i^{-1}\sum_{j\in N[i]}\mu_jr_j .
\]
Since $0\le\sum_{j\in N[i]}\mu_jr_j\le D_i\le {\widehat D_i}$, we have $0\le {\bar r_i}\le 1$.
Take $0\le {\beta'}<1$ and let $\mu_i({\beta'})=(1-{\beta'}r_i)\mu_i$.
Here ${\beta'}$ is the fraction by which the coordinates with negative partial derivatives are simultaneously reduced.
The value ${\beta'}=0$ corresponds to the state before the update, and ${\beta'}=\beta$ gives the updated state chosen by the algorithm.
The definition gives ${\widehat D_i}({\beta'})={\widehat D_i}-{\beta'}\sum_{j\in N[i]}\mu_jr_j={\widehat D_i}(1-{\beta'}{\bar r_i})$.
Downward closure of the feasible marginals implies that all marginals along this path are feasible.
We also have
\[
\begin{aligned}
\sum_i {F_i}({\bar r_i}-r_i)
 &=\sum_i \widetilde w_i\mu_i\sum_{j\in N[i]}\mu_j r_j-\sum_j\mu_jr_j\widetilde w_j{\widehat D_j}\\
 &=\sum_j\mu_jr_j\left(\sum_{i\in N[j]} \widetilde w_i\mu_i-\widetilde w_j{\widehat D_j}\right)
 =-\sum_j\mu_jr_j\partial_j={F_-} .
\end{aligned}
\]
Since ${F_i}\ge0$ and ${\bar r_i}-r_i\le1$, this equality gives ${F_-}\le\sum_i{F_i}={F}$.
The definition of ${F_-}$ also gives ${F_-}\ge0$.
When the update is triggered, ${F_-}>\eta^2{F}/(16{\Lambda})\ge0$, so ${F}\ge {F_-}>0$.
Among the powers of two not exceeding ${F_-}/(4{F})$, the largest, $\beta$, satisfies ${F_-}/(8{F})\le \beta \le {F_-}/(4{F})\le1/4$ because the next larger power is $2\beta$.
The new term indexed by $i$ equals ${F_i}(1-\beta r_i)/(1-\beta {\bar r_i})$, and
\[
\frac {1-\beta r_i}{1-\beta {\bar r_i}}-1
=\frac {\beta ({\bar r_i}-r_i)}{1-\beta {\bar r_i}}=\beta ({\bar r_i}-r_i)+\frac {\beta^2{\bar r_i}({\bar r_i}-r_i)}{1-\beta {\bar r_i}}.
\]
The denominator is at least $3/4$, and the numerator satisfies ${\bar r_i}({\bar r_i}-r_i)\ge -1$ before multiplication by the squared step size.
Thus the last term is at least $-2\beta^2$.
Multiplying by ${F_i}$, summing, and using $2\beta {F}\le {F_-}/2$ yields
\[
{F}\bigl(\mu(\beta)\bigr)-{F}(\mu)\ge \beta {F_-}-2\beta^2{F}\ge \beta {F_-}/2\ge {F_-}^2/(16{F}).
\]
\end{proof}
\noindent\textbf{Role.}
The partial derivatives determine which coordinates to shrink, and ${F_-}^2/(16{F})$ is a lower bound on the actual increase over the full step.
Lemma~\ref{lem21} uses this bound to limit the number of executions of Step~$3$.
Lemma~\ref{lem20} also uses the identity for the positive partial derivatives to bound the linear cost.

\begin{lemma}[Positive partial derivatives and edgewise variation at a prepared state]\label{lem15}
At a prepared state as in Definition~\ref{def12}, the weighted sum of positive partial derivatives and the variation across conflict edges satisfy
\[
\sum_i \mu_i[\partial_i]_+={F_{\alpha}}+{F_-}\le\frac {\eta^2 {F}}8,\qquad {\mathcal E_w}\le\eta {F} .
\]
\end{lemma}
\begin{proof}
If ${F}=0$, then every term ${F_i}=w_i\mu_i/{\widehat D_i}$ vanishes.
Since $w_i,{\widehat D_i}>0$, we have $\mu_i=0$ for every $i$, and hence ${F_{\alpha}}={F_-}={\mathcal E_w}=0$.
Assume henceforth that ${F}>0$.
Lemma~\ref{lem14} gives $\sum_i\mu_i[\partial_i]_+={F_{\alpha}}+{F_-}$.
The definition of a prepared state gives ${F_{\alpha}}\le{\tau} {F}$ and ${F_-}\le\eta^2{F}/(16{\Lambda})$.
Since ${\tau}=\eta^2/(1024{\Gamma})$ and ${\Gamma},{\Lambda}\ge1$, we have ${F_{\alpha}}+{F_-}\le(1/1024+1/16)\eta^2{F}\le\eta^2{F}/8$.

We next bound ${\mathcal E_w}$, counting each unordered edge once.
Since $D_i\le1$ and $0<\alpha\le {\varepsilon_0}/64<1$, we have $\alpha\le {\widehat D_i}=D_i+\alpha\le2$.
Let ${\underline w}$ be the lower bound on the weights in the current block.
From ${\underline w}\le w_i\le {\underline w}{\rho_w}$ and $\widetilde w_i=w_i/\widehat D_i^2$ we obtain ${\underline w}/4\le \widetilde w_i\le {\underline w}{\rho_w}/\alpha^2$.
Define
\[
\Lambda_i = \ln\frac{\underline w\,\rho_w}{\alpha^2\widetilde w_i}
          = \ln\frac{\underline w\,\rho_w}{w_i} + 2\ln\frac{\widehat D_i}{\alpha}.
\]
The bounds on $\widetilde w_i$ give $0\le\Lambda_i\le\ln(4\rho_w/\alpha^2)\le\log_2(4\rho_w/\alpha^2)\le\Lambda$.
In the proof of Lemma~\ref{lem14}, multiply the identity $\partial_i=\alpha \widetilde w_i+\sum_{j\in N[i]}\mu_j(\widetilde w_i-\widetilde w_j)$ by $\mu_i\Lambda_i$ and sum over $i$.
Since $\Lambda_i-\Lambda_j=-\ln(\widetilde w_i/\widetilde w_j)$, the contribution of edge $\{i,j\}$ to the double sum is $-\mu_i\mu_j(\widetilde w_i-\widetilde w_j)\ln(\widetilde w_i/\widetilde w_j)$.
Hence
\[
\begin{aligned}
{\mathcal E_{\log}}&:=\sum_{\{i,j\}\in {E}(G[{V_t}])}\mu_i\mu_j(\widetilde w_i-\widetilde w_j)\ln(\widetilde w_i/\widetilde w_j)\\
&=\alpha\sum_i \widetilde w_i\mu_i\Lambda_i-\sum_i\mu_i\partial_i\Lambda_i.
\end{aligned}
\]
The second term satisfies $-\sum_i\mu_i\partial_i\Lambda_i\le\sum_i\mu_i[-\partial_i]_+{\Lambda}={F_-}{\Lambda}$.
For the first term, $F_i=w_i\mu_i/\widehat D_i$, $\widetilde w_i=w_i/\widehat D_i^2$, and $w_i\ge\underline w$ give
\[
\alpha \widetilde w_i\mu_i=F_i\,\frac{\alpha}{\widehat D_i},\qquad
\Lambda_i\le\ln \rho_w+2\ln(\widehat D_i/\alpha).
\]
With weights $F_i/F$, the weighted mean of the quantities $\alpha/\widehat D_i$ is $F_{\alpha}/F\le\tau<1/{\rm e}$.
The function $y\mapsto y\ln(1/y)$ is concave on the positive real axis and increasing on $(0,1/{\rm e}]$.
Jensen's inequality and monotonicity give
\[
\sum_i\frac{F_i}{F}\frac{\alpha}{\widehat D_i}\ln\frac{\widehat D_i}{\alpha}\le\frac{F_{\alpha}}{F}\ln\frac{F}{F_{\alpha}}\le\tau\ln(1/\tau).
\]
Thus
\[
\alpha\sum_i\widetilde w_i\mu_i\Lambda_i
\le F_{\alpha}\ln \rho_w+2F\tau\ln(1/\tau)
\le F\tau\bigl(\ln \rho_w+2\ln(1/\tau)\bigr).
\]
To check the constants, note that $\ln {\rho_w},\ln(1/\eta)\le {\Gamma}$.
From ${\Gamma}\ge2$, $\ln {\Gamma}\le {\Gamma}-1$, and $\ln1024<7$ we obtain $\ln(1024{\Gamma})\le6{\Gamma}$, and hence $\ln(1/{\tau})=\ln(1024{\Gamma})+2\ln(1/\eta)\le8{\Gamma}$.
It follows that
\[
{\mathcal E_{\log}}\le {F}\frac{\eta^2}{1024{\Gamma}}({\Gamma}+16{\Gamma})+\frac{\eta^2 {F}}{16}
=\frac{81}{1024}\eta^2{F}\le\frac{\eta^2{F}}8 .
\]
We now convert the logarithmic bound into a bound on ${\mathcal E_w}$.
For $s\ge1$, the function $\ln s-2(s-1)/(s+1)$ vanishes at $1$ and has derivative $(s-1)^2/[s(s+1)^2]\ge0$.
Taking $s=x/y$ with $x\ge y>0$ and multiplying by $x-y$ gives $(x-y)\ln(x/y)\ge 2(x-y)^2/(x+y)$.
Interchanging $x,y$ shows that the same bound holds for all $x,y>0$.
Since $D_i\le {\widehat D_i}$, we have
\[
\sum_{\{i,j\}\in {E}(G[{V_t}])}\mu_i\mu_j(\widetilde w_i+\widetilde w_j)
=\sum_i \widetilde w_i\mu_i\sum_{j\in N[i]\setminus\{i\}}\mu_j\le\sum_i \widetilde w_i\mu_i {\widehat D_i}={F} .
\]
Multiply and divide each summand of ${\mathcal E_w}$ by $\sqrt{\widetilde w_i+\widetilde w_j}$, then apply the Cauchy--Schwarz inequality and the preceding logarithmic bound to obtain
\[
\begin{aligned}
{\mathcal E_w}^2&\le\left(\sum_{\{i,j\}\in {E}(G[{V_t}])}\mu_i\mu_j(\widetilde w_i+\widetilde w_j)\right)
\left(\sum_{\{i,j\}\in {E}(G[{V_t}])}\mu_i\mu_j\frac{(\widetilde w_i-\widetilde w_j)^2}{\widetilde w_i+\widetilde w_j}\right)\\
&\le {F}{\mathcal E_{\log}}/2\le\eta^2{F}^2/16 .
\end{aligned}
\]
Taking square roots gives ${\mathcal E_w}\le\eta {F}/4\le\eta {F}$.
\end{proof}
\noindent\textbf{Role.}
Both bounds hold when the algorithm reaches a prepared state.
Lemma~\ref{lem20} uses ${F_{\alpha}}+{F_-}$ to bound the linear cost of deleting a neighborhood and ${\mathcal E_w}$ to bound the quadratic cost due to differences in effective weight along edges.
When $F>0$ and $\alpha\ge\alpha_{\min}$, Lemma~\ref{lem20} combines these estimates with Lemma~\ref{lem19} to prove that an independent set meets the retention criterion.

\subsection{A quarter bound for deleting two vertices together}\label{sec32}
When the algorithm retains an independent set $A$, it sets all marginals in $N[A]$ to zero, removing every vertex there with positive marginal from the positive support.
We refer to setting a vertex's marginal to zero as deleting that vertex.
To control the quadratic term in~\eqref{eq04}, we need to bound the cost of deleting two vertices together.

\begin{definition}[Intensities and hits]\label{def16}
Assign each candidate independent set $A$ a nonnegative coefficient $b_A$, called its intensity.
Let $b_i=\sum_{A\ni i}b_A$ be the total intensity of selecting $i$, and let $B=\sum_Ab_A w(A)$ be the intensity-weighted total gain.
The intensities need not sum to $1$.
Write $h_A(u)=\mathbf 1\{A\cap N[u]\ne\varnothing\}$.
If $h_A(u)=1$, we say that $A$ hits $u$.
By symmetry of closed neighborhoods, this is equivalent to $u\in N[A]$.
\end{definition}
Reversing the order of summation gives $B=\sum_i w_i b_i$.
Retaining $A$ selects the vertices of $A$ and simultaneously sets to zero the marginals of all vertices in $N[A]$.
We construct the intensities in three steps and bound the cost of simultaneously deleting good-neighbor pairs.

Let ${\mathcal D_2}$ denote the weighted cost of simultaneously deleting the endpoints of a good-neighbor pair in a single retention step, namely
\[
{\mathcal D_2}=\sum_Ab_A\sum_u\sum_{v\in N_2[u]}\widetilde w_u\mu_u\mu_v h_A(u)h_A(v).
\]
The sum runs over ordered pairs $(u,v)$ of vertices and allows $u=v$.
When $u\ne v$, the two orientations of the same pair are charged separately, with coefficients $\widetilde w_u$ and $\widetilde w_v$, respectively.
Fix a prepared state with ${F}>0$ and $\alpha\ge\alpha_{\min}$, and use the parameters of Section~\ref{sec24}.
Let ${\underline w}$ be the lower endpoint of the weight interval for this block.
Then ${\underline w}>0$ and every vertex satisfies ${\underline w}\le w_i<2^{n_+} {\underline w}\le {\rho_w}{\underline w}$.
We use $w_i$ to compute gains and costs throughout.
Call a vertex low if $\mu({N_2[i]})<{\widehat D_i}/8$, and let ${V_{\rm h}}$ be the set of all remaining vertices, called high vertices.

For a vertex set $H$, write $\widetilde\mu(H)=\sum_{j\in H}\widetilde w_j\mu_j$.
In particular, $\widetilde\mu(N_2[i])$ is the total weighted mass of the good neighbors of $i$.
Before sampling, assign low and high vertices their respective coefficients by setting
\[
{b}_i^0=
\begin{cases}
\mu_i/{\widehat D_i}, & i\notin{V_{\rm h}},\\
\mu_i{\widetilde\mu(N_2[i])}/{\underline w}, & i\in{V_{\rm h}}.
\end{cases}
\]
The intensity of a high vertex depends on ${\widetilde\mu(N_2[i])}/{\underline w}$.
If all weights in the block and the lower endpoint ${\underline w}$ are multiplied by the same positive number, then ${\widetilde\mu(N_2[i])}$ and ${\underline w}$ scale by the same factor, so the intensity is unchanged.
The total gain before sampling is $B^0=\sum_i w_i {b}_i^0$.

\begin{lemma}[Intensities of candidate independent sets and a lower bound on total gain]\label{lem17}
For each candidate sampling scale ${s}\in\{s_1,\ldots,s_{n_s}\}$, the independent sets in the positive support whose sizes satisfy $1\le |A|\le L$ can be assigned intensities simultaneously so that
\[
0\le {b}_i\le {b}_i^0\le 2{\rho_w}\mu_i/{\widehat D_i},\qquad
0\le B^0-B\le 3\xi {F}/1024,\qquad B\ge {F}/32.
\]
\end{lemma}
\begin{proof}
Each low vertex $i$ contributes the singleton $\{i\}$ with intensity ${b}_i^0=\mu_i/{\widehat D_i}$.
For each center $j$, every update only decreases marginal coordinates or sets them to zero.
If a vertex has initial inclusion probability $L\mu_i^0>0$, keeping it in the configuration with probability $\mu_i/\mu_i^0$ gives it inclusion probability $(L\mu_i^0)(\mu_i/\mu_i^0)=L\mu_i$.
Vertices with zero initial marginal never occur.
Removing vertices from a configuration preserves independence and the size bound.
Thus row $j$ still has a local configuration distribution consistent with the current marginal vector $\mu$ (Lemma~\ref{lem07}).
Let $x_{j,M'}$ be the current probability that center $j$ uses configuration $M'$.
Replace each configuration $M'$ by $M'\cap {N_2[j]}\cap{V_{\rm h}}$.
The probability of the resulting configuration $M$ is
\[
x^{\rm h}_{j,M}
=\sum_{M':\,M'\cap {N_2[j]}\cap{V_{\rm h}}=M}x_{j,M'} .
\]
The support of this distribution still consists of independent sets of size at most $L$.
Each high vertex $i\in {N_2[j]}$ has inclusion probability exactly $L\mu_i$.
For each $M$ in the support, let ${b_{j,M}}=\mu_j\widetilde w_jx^{\rm h}_{j,M}/({\underline w}L)$.
If each $i\in M$ is counted with coefficient ${b_{j,M}}$, the total coefficient of a high vertex $i$ is
\[
\sum_j\sum_{M\ni i}{b_{j,M}}
=\sum_{j\in {N_2[i]}}\frac{\mu_j\widetilde w_j}{{\underline w}L}\sum_{M\ni i}x^{\rm h}_{j,M}
=\sum_{j\in {N_2[i]}}\frac{\mu_j\widetilde w_j}{{\underline w}L} L\mu_i=\mu_i{\widetilde\mu(N_2[i])}/{\underline w}={b}_i^0 .
\]
Here we used the equivalence of $i\in {N_2[j]}$ and $j\in {N_2[i]}$.
Every $j\in {N_2[i]}$ satisfies $\widetilde w_i/2\le \widetilde w_j\le 2\widetilde w_i$.
For high vertices, ${\widehat D_i}/8\le \mu({N_2[i]})\le D_i\le {\widehat D_i}$ and ${\underline w}\le w_i\le {\rho_w}{\underline w}$ give
\[
\begin{aligned}
{\widetilde\mu(N_2[i])}&\ge \widetilde w_i \mu({N_2[i]})/2\ge \widetilde w_i{\widehat D_i}/16=\frac {w_i}{16{\widehat D_i}}\ge\frac {\underline w}{16{\widehat D_i}},\\
{\widetilde\mu(N_2[i])}&\le2\widetilde w_i \mu({N_2[i]})\le2\widetilde w_i{\widehat D_i}=\frac{2w_i}{\widehat D_i}\le\frac{2{\rho_w}{\underline w}}{\widehat D_i}.
\end{aligned}
\]
Thus ${b}_i^0=\mu_i{\widetilde\mu(N_2[i])}/{\underline w}$ for a high vertex lies between $\mu_i/(16{\widehat D_i})$ and $2{\rho_w}\mu_i/{\widehat D_i}$.
The coefficient ${b}_i^0=\mu_i/{\widehat D_i}$ for a low vertex satisfies the same bounds.
Multiplying each vertex bound by $w_i$ and summing over $i$ yields
\begin{equation}\label{eq05}
\frac{\mu_i}{16{\widehat D_i}}\le {b}_i^0\le\frac{2{\rho_w}\mu_i}{\widehat D_i},\qquad {F}/16\le B^0\le 2{\rho_w}{F} .
\end{equation}

Among the candidate scales in Section~\ref{sec24}, fix any ${s}\in\{s_1,\ldots,s_{n_s}\}$.
All centers use the same ${s}$, with $\nu=\xi/(1024{\rho_w})$ as specified there.
If $|M|<{s}/\nu$, omit $M$.
For each remaining $M$, sample independently and uniformly from $M$ with replacement ${s}$ times and let $A_{s}(M)$ be the set of distinct sampled vertices.
Add the contributions to the same candidate set from different centers, configurations, and singleton sets.
For each nonempty independent set $A$, the resulting intensity is
\[
b_A=\sum_{i\notin{V_{\rm h}}}\frac{\mu_i}{\widehat D_i}\mathbf 1\{A=\{i\}\}
+\sum_{j,M:\,|M|\ge {s}/\nu}{b_{j,M}}\frac{|M|}{s}\Pr\bigl(A_{s}(M)=A\bigr).
\]
For $i\in M$, consider the event of selecting $i$ on each draw.
The sum ${s}/|M|$ of these event probabilities gives an upper bound on the probability of at least one selection.
Subtracting the sum of the pairwise intersection probabilities gives the lower bound ${s}/|M|-\binom{{s}}{2}/|M|^2$.
Multiplying the upper and lower bounds by $|M|/s$ gives
\[
1-\nu\le1-\frac{{s}-1}{2|M|}\le\frac{|M|}{s}\Pr(i\in A_{s}(M))\le1 ,
\]
since ${s}/|M|\le\nu$.
Multiplying by ${b_{j,M}}$ shows that the contribution of a configuration $M$ meeting the size threshold to ${b}_i$ lies between $(1-\nu){b_{j,M}}$ and ${b_{j,M}}$.
The intensity of a low vertex remains ${b}_i^0$.
The weighted loss from omitting small configurations is at most
\[
{\rho_w}{\underline w}\sum_{j,M:\,|M|<{s}/\nu}{b_{j,M}}|M|
\le\frac{{\rho_w}{s}}{\nu L}\sum_j\mu_j \widetilde w_j\le\frac{{\rho_w}{s}{F}}{\nu L\alpha_{\min}},
\]
Here we first use $w(M)\le {\rho_w}{\underline w}|M|$.
We substitute ${b_{j,M}}=\mu_j\widetilde w_jx^{\rm h}_{j,M}/({\underline w}L)$, cancel ${\underline w}$, use $\sum_Mx^{\rm h}_{j,M}=1$, and finally apply ${\widehat D_j}\ge\alpha_{\min}$ and $\sum_j\mu_j \widetilde w_j {\widehat D_j}={F}$.
The loss from drawing a vertex more than once is at most $\nu B^0$.
Hence
\begin{equation}\label{eq06}
{b}_i\le {b}_i^0,\qquad B^0-B\le\left(2{\rho_w}\nu+\frac{{\rho_w}{s}}{\nu L\alpha_{\min}}\right){F}.
\end{equation}
Since $2{\rho_w}\nu=2\xi/1024$ and ${\rho_w}{s}/(\nu L\alpha_{\min})\le\xi/1024$, the total loss is at most $3\xi {F}/1024$.
It follows that $B\ge {F}/16-3\xi {F}/1024\ge(64-3){F}/1024>{F}/32$.
A singleton at a low vertex can have positive intensity only if $\mu_i>0$, and no configuration with positive probability contains a vertex with zero marginal.
Each $A_{s}(M)$ is a nonempty subset of $M$.
Its vertices therefore have positive marginals, are pairwise nonadjacent, and number at most $L$.
\end{proof}
\noindent\textbf{Role.}
The quantity $B$ is the intensity-weighted total gain of the candidates.
At every sampling scale, this gain is at least ${F}/32$, so the scale in the next step can be chosen solely on the basis of the cost of simultaneous deletion.
The distribution is used in the proof.
The algorithm checks the net gain of each candidate independent set.

Write $N_4[j]=\{i\in N[j]:\widetilde w_j/4\le \widetilde w_i\le 4\widetilde w_j\}$ and let $\mu_{ju}=\mu(N_4[j]\cap N_4[u])$.
Define the scale-independent nonnegative sum
\begin{equation}\label{eq07}
{\mathcal D_1}=\frac1{\underline w}\sum_{i\in{V_{\rm h}}}\mu_i\sum_{j,u,v\in {N_2[i]}}\widetilde w_j\mu_j \widetilde w_u\mu_u\mu_v
\mathbf 1\{v\in {N_2[u]}\}\mathbf 1\{\max({\mu_{ju}},{\mu_{jv}})<{\xi_s} {\widehat D_j}\} .
\end{equation}
In this sum, $j$ is the center of the configuration, $i$ is a vertex drawn from it, and $u,v$ are the two vertices hit by the same draw.
The two common-neighborhood conditions control the cases in which the center belongs to the closed neighborhood of one of the two vertices.
For example, if $j\in N[u]$, the good-neighbor conditions in~\eqref{eq07} imply that $u$ belongs to both ${N_4[j]}$ and ${N_4[v]}$.
For fixed $j,v$, the total mass of these $u$ is at most ${\mu_{jv}}$.
Interchanging $u,v$ bounds the other case by ${\mu_{ju}}$.
Once these two contributions are removed, $u\in N[v]$ and $j\notin N[v]$.
This yields the complementary masses used in Lemma~\ref{lem19}.

\begin{lemma}[Choosing a sampling scale and isolating the cost of a single draw]\label{lem18}
Section~\ref{sec24} specifies $n_s$ candidate scales $s_1,\ldots,s_{n_s}$, where $n_s$ also serves as the upper threshold on the expected number of hits.
Among the candidate scales from Lemma~\ref{lem17}, there is a scale ${s}$ whose intensities satisfy
\[
{\mathcal D_2}\le\frac1{32}\sum_{i\notin{V_{\rm h}}}w_i {b}_i^0+18\rho_w^2{\mathcal E_w}+{\mathcal D_1}+
\rho_w^3 {F}\left(\frac{96}{n_s}+16{\xi_s}+\frac{48}{{s}}\right).
\]
\end{lemma}
\begin{proof}
\textbf{Hits through neighbors with substantially different effective weights.}
Write $h_A^{(2)}(u)=\mathbf 1\{A\cap N_2[u]\ne\varnothing\}$.
Fix a candidate set $A$ and two endpoints $u,v$ that it hits.
If $A$ meets both $N_2[u]$ and $N_2[v]$, then both endpoints are hit through good neighbors.
Otherwise $h_A^{(2)}(u)h_A^{(2)}(v)=0$, so the good neighborhood of at least one endpoint is disjoint from $A$.
If this endpoint is $u$, then $A$ contains some $i\in N[u]\setminus N_2[u]$.
The same argument applies at $v$.
Summing the two cases gives an upper bound on the cost even if a pair of endpoints is counted in both.
First consider endpoint $u$.
For each $i\in N[u]\setminus N_2[u]$, the intensities of all candidate sets containing $i$ sum to $b_i\le b_i^0$.
Using $\sum_{v\in {N_2[u]}}\mu_v=\mu({N_2[u]})\le D_u$, the total cost for the first endpoint is at most
\[
\sum_u\sum_{i\in N[u]\setminus {N_2[u]}}{b}_i^0\widetilde w_u\mu_u D_u.
\]
By~\eqref{eq05} and the inequality
\[
\frac{\widetilde w_u D_u}{\widehat D_i}\le\frac{\widetilde w_u{\widehat D_u}}{\widehat D_i}
=\sqrt{\frac{w_u}{w_i}}\sqrt{\widetilde w_u\widetilde w_i}\le\frac{\sqrt {\rho_w}}2(\widetilde w_u+\widetilde w_i)
\]
the preceding expression is at most
\[
\rho_w^{3/2}\sum_u\sum_{i\in N[u]\setminus {N_2[u]}}\mu_i\mu_u(\widetilde w_i+\widetilde w_u)
\le3\rho_w^{3/2}\sum_u\sum_{i\in N[u]\setminus {N_2[u]}}\mu_i\mu_u|\widetilde w_i-\widetilde w_u|
\le6\rho_w^{3/2} {\mathcal E_w} .
\]
Indeed, if $x=\max(\widetilde w_i,\widetilde w_u)>2y=2\min(\widetilde w_i,\widetilde w_u)$, then $3(x-y)-(x+y)=2(x-2y)>0$.
Each bad edge occurs twice in the double sum.
Interchanging $u,v$ to bound the cost for the second endpoint, we use $v\in {N_2[u]}$ to obtain $\widetilde w_u\le2\widetilde w_v$.
The total loss for the two endpoints is therefore at most $18\rho_w^{3/2} {\mathcal E_w}\le18\rho_w^2 {\mathcal E_w}$.
It remains to count the cost when both endpoints are hit through good neighbors.
For a singleton $\{i\}$ at a low vertex, such endpoints $u,v$ both lie in ${N_2[i]}$, and $\widetilde w_u\le2\widetilde w_i$.
Fix a low vertex $i$.
Dropping the restriction $v\in {N_2[u]}$ gives the cost bound
\[
{b}_i^0\sum_{u,v\in {N_2[i]}}2\widetilde w_i\mu_u\mu_v=2{b}_i^0\widetilde w_i \mu({N_2[i]})^2
\le 2{b}_i^0\widetilde w_i({\widehat D_i}/8)^2=w_i {b}_i^0/32 .
\]
The low vertices together contribute at most $1/32$ of their total gain before sampling.

\textbf{Choosing the sampling scale.}
Before comparing the scales, fix the configuration distribution $x^{\rm h}_{j,\cdot}$ at each center.
In Lemma~\ref{lem17} the resulting coefficients $b_{j,M}$ are then the same at every scale.
Fix a center $j$ and a nonempty configuration $M$ at that center.
For a vertex set $H$, write $\Pr_M(H)=|M\cap H|/|M|$.
This is the probability that a single uniform draw from $M$ lies in $H$.
In particular,
\[
\Pr_M({N_2[u]})=\frac{|M\cap {N_2[u]}|}{|M|},\qquad \Pr_M({N_2[u]}\cap {N_2[v]})=\frac{|M\cap {N_2[u]}\cap {N_2[v]}|}{|M|}.
\]
We make no draws from the empty configuration and assign its hit events probability zero.
If $\Pr_M({N_2[u]})>0$, then some $i\in {N_2[j]}\cap {N_2[u]}$ exists.
Thus both $\widetilde w_u/\widetilde w_i$ and $\widetilde w_i/\widetilde w_j$ lie in $[1/2,2]$, and multiplying gives $1/4\le \widetilde w_u/\widetilde w_j\le4$.
Using ${\widehat D_u}/{\widehat D_j}=\sqrt{w_u\widetilde w_j/(w_j\widetilde w_u)}$ gives ${\widehat D_u}\le2\sqrt {\rho_w} {\widehat D_j}$.
Similarly, for $i\in M\subseteq {N_2[j]}$ we have ${\widehat D_i}\le\sqrt{2{\rho_w}}\,{\widehat D_j}$.
For $M\ne\varnothing$, symmetry of the good-neighbor relation and $\mu({N_2[i]})\le {\widehat D_i}$ give
\begin{equation}\label{eq08}
\begin{aligned}
\sum_u\mu_u\Pr_M({N_2[u]})&=\frac1{|M|}\sum_{i\in M}\sum_{u\in {N_2[i]}}\mu_u
\le\frac1{|M|}\sum_{i\in M}{\widehat D_i}\le\sqrt{2{\rho_w}}\,{\widehat D_j}\le2{\rho_w} {\widehat D_j},\\
\widetilde w_u\sum_{v\in {N_2[u]}}\mu_v&\le \widetilde w_u{\widehat D_u}\le4\widetilde w_j\cdot2\sqrt {\rho_w} {\widehat D_j}\le8{\rho_w} \widetilde w_j {\widehat D_j}\qquad(\Pr_M({N_2[u]})>0).
\end{aligned}
\end{equation}
Moreover, substituting $|M|=\sum_i\mathbf 1\{i\in M\}$ gives
$\sum_Mx^{\rm h}_{j,M}|M|=\sum_{i\in {N_2[j]}\cap{V_{\rm h}}}L\mu_i\le LD_j$, and hence
\begin{equation}\label{eq09}
\sum_{j,M}{b_{j,M}}|M|w_j\le\frac1{\underline w}\sum_j\mu_j \widetilde w_j D_jw_j\le {\rho_w}\sum_j\mu_j \widetilde w_j {\widehat D_j}={\rho_w}{F}.
\end{equation}

If both good neighborhoods are hit, a single draw may hit both, or different draws may hit them separately.
For any one of the ${s}$ draws, the probability that it hits both neighborhoods is $\Pr_M({N_2[u]}\cap {N_2[v]})$.
Among the ${s}({s}-1)$ ordered pairs of distinct positions, the probability that a specified first draw hits $u$ and the second hits $v$ is $\Pr_M({N_2[u]})\Pr_M({N_2[v]})$, since the two draws are independent.
Bounding the probability of a joint hit by the individual hit probabilities and by the union of the events above gives the upper bound
\[
\min\{1,{s}\Pr_M({N_2[u]}),{s}\Pr_M({N_2[v]}),{s}\Pr_M({N_2[u]}\cap {N_2[v]})+{s}^2\Pr_M({N_2[u]})\Pr_M({N_2[v]})\}.
\]
To obtain the intensity in the cost sum, multiply the probability by $|M|/{s}$ and by ${b_{j,M}}$.
The quantity ${s}\Pr_M({N_2[u]})$ is the expected number of the ${s}$ draws that fall in ${N_2[u]}$.
For the algorithm's parameters $0<{\xi_s}<1<{n_s}$, split the possible values of ${s}\Pr_M({N_2[u]})$ into the three ranges $[{n_s},\infty)$, $({\xi_s},{n_s})$, and $[0,{\xi_s}]$.
In the first range, bound the probability of hitting both vertices by $1$ and then use $|M|/{s}\le |M| \Pr_M({N_2[u]})/{n_s}$.
By~\eqref{eq08}, the cost when the first vertex lies in this range is at most
\[
\sum_{j,M}{b_{j,M}}\frac{|M|}{n_s}\,8{\rho_w} \widetilde w_j {\widehat D_j}\sum_u\mu_u\Pr_M({N_2[u]})
\le\frac{16\rho_w^2}{n_s}\sum_{j,M}{b_{j,M}}|M| w_j ,
\]
where $8{\rho_w} \widetilde w_j{\widehat D_j}\cdot 2{\rho_w} {\widehat D_j}=16\rho_w^2 w_j$.
If the second vertex lies in this range, interchange $u,v$.
Since $\widetilde w_u\le2\widetilde w_v$, the added cost is at most twice the bound for the first vertex.
By~\eqref{eq09}, the total cost when at least one vertex lies in this range is at most $48\rho_w^3{F}/{n_s}$.

In the intermediate range, if the sampled set hits both good neighborhoods, at least one draw lies in $N_2[u]$.
Hence
\[
\frac{|M|}{s}\Pr\bigl(A_s(M)\cap N_2[u]\ne\varnothing,\ A_s(M)\cap N_2[v]\ne\varnothing\bigr)
\le |M|\Pr_M(N_2[u]).
\]
Each scale $s_r$ corresponds to the interval $(\xi_s/s_r,n_s/s_r)$.
These intervals are pairwise disjoint.
For fixed $j,M,u$, the probability $\Pr_M({N_2[u]})$ is determined by the configuration $M$ before sampling.
Thus $\Pr_M({N_2[u]})$ can belong to at most one intermediate interval.
Indeed, two consecutive scales satisfy $s_{r+1}\ge 2n_ss_r/\xi_s$, so $n_s/s_{r+1}\le \xi_s/(2s_r)$.
Hence
\[
\sum_{r=1}^{n_s}\mathbf 1\{\xi_s<s_r\Pr_M({N_2[u]})<n_s\}\le1.
\]
Summing over all centers, configurations, and scales, the total cost when the first vertex lies in the intermediate range is at most
\[
\begin{aligned}
&\sum_{j,M:\,|M|>0}{b_{j,M}}|M|\sum_u\mu_u\Pr_M({N_2[u]})
\left(\sum_{r=1}^{n_s}\mathbf 1\{\xi_s<s_r\Pr_M({N_2[u]})<n_s\}\right)\widetilde w_u\mu({N_2[u]})\\
&\qquad\le 16\rho_w^2\sum_{j,M}{b_{j,M}}|M|w_j\le16\rho_w^3{F} .
\end{aligned}
\]
The total cost when the second vertex lies in the intermediate range is at most $2\cdot16\rho_w^3{F}$, giving a combined bound of $48\rho_w^3{F}$.
Omitting small configurations can only decrease these nonnegative sums.
Averaging the combined cost for all centers over the $n_s$ scales gives a single scale $s\in\{s_1,\ldots,s_{n_s}\}$ for which the total cost from the intermediate range is at most $48\rho_w^3{F}/n_s$.
It remains to consider terms satisfying ${s}\Pr_M({N_2[u]})\le{\xi_s}$ and ${s}\Pr_M({N_2[v]})\le{\xi_s}$.
The contribution from two distinct draws satisfies
\[
|M|{s}\Pr_M({N_2[u]})\Pr_M({N_2[v]})\le |M|{\xi_s}\Pr_M({N_2[u]}).
\]
Summing directly over ordered pairs and using~\eqref{eq08} and~\eqref{eq09} gives
\[
\sum_{j,M:\,|M|>0}{b_{j,M}}|M|{\xi_s}\sum_u\mu_u\Pr_M({N_2[u]})\widetilde w_u\mu({N_2[u]})
\le16\rho_w^2{\xi_s}\sum_{j,M}{b_{j,M}}|M|w_j\le16\rho_w^3{\xi_s} {F}.
\]

\textbf{Hitting both vertices in a single draw.}
We bound the contribution from a single vertex $i\in M$ hitting both endpoints $u,v$.
If $i\in {N_4[j]}$, then ${\widehat D_i}\le2\sqrt {\rho_w} {\widehat D_j}$ and $\mu({N_4[i]})\le D_i\le {\widehat D_i}$.
Reversing the order of summation using the symmetry of ${N_4[i]}$ gives
\[
\sum_u\mu_u {\mu_{ju}}=\sum_{i\in {N_4[j]}}\mu_i\mu({N_4[i]})
\le2\sqrt {\rho_w} {\widehat D_j}\mu({N_4[j]})\le2\sqrt {\rho_w} {\widehat D_j}D_j\le2{\rho_w} {\widehat D_j}^2.
\]
Let ${O_j}=\{u:{\mu_{ju}}\ge{\xi_s} {\widehat D_j}\}$.
Then ${\xi_s} {\widehat D_j}\mu({O_j})\le\sum_{u\in {O_j}}\mu_u {\mu_{ju}}\le2{\rho_w} {\widehat D_j}^2$.
Dividing by ${\xi_s} {\widehat D_j}>0$ gives $\mu({O_j})\le2{\rho_w} {\widehat D_j}/{\xi_s}$.
If the first vertex satisfies $u\in {O_j}$, the joint-hit term in the current range satisfies $|M| \Pr_M({N_2[u]}\cap {N_2[v]})\le |M|{\xi_s}/{s}$.
Only terms with $\Pr_M({N_2[u]})>0$ contribute, so the second bound in~\eqref{eq08} applies.
Summing first over $u\in {O_j}$ gives the factor $8{\rho_w} \widetilde w_j {\widehat D_j}\mu({O_j})$.
Allowing the second vertex to belong to ${O_j}$ adds at most twice this bound.
Substituting the bound on $\mu({O_j})$ gives
\[
\sum_{j,M}{b_{j,M}}|M|\frac{\xi_s}{s}\,24{\rho_w} \widetilde w_j{\widehat D_j}\frac{2{\rho_w}{\widehat D_j}}{\xi_s}
\le\frac{48\rho_w^3}{{s}}{F} .
\]
For the remaining single-draw terms, we keep the condition ${\mu_{ju}},{\mu_{jv}}<{\xi_s} {\widehat D_j}$.
We drop the two restrictions ${s}\Pr_M({N_2[u]}),{s}\Pr_M({N_2[v]})\le{\xi_s}$ and $|M|\ge {s}/\nu$.
All terms are nonnegative, so these changes can only increase the sum.
For fixed $j,u,v$, we have $|M|\Pr_M({N_2[u]}\cap {N_2[v]})=|M\cap {N_2[u]}\cap {N_2[v]}|$.
The expectation of this quantity is the sum of the inclusion probabilities of the common members.
For every high vertex $i\in {N_2[j]}$, the current local distribution $x^{\rm h}_{j,\cdot}$ gives inclusion probability $L\mu_i$.
Therefore
\[
\begin{aligned}
\sum_M{b_{j,M}}|M\cap {N_2[u]}\cap {N_2[v]}|
&=\frac{\widetilde w_j\mu_j}{{\underline w}L}\sum_{i\in{V_{\rm h}}\cap {N_2[j]}\cap {N_2[u]}\cap {N_2[v]}}\sum_{M\ni i}x^{\rm h}_{j,M}\\
&=\frac{\widetilde w_j\mu_j}{\underline w}\sum_{i\in{V_{\rm h}}\cap {N_2[j]}\cap {N_2[u]}\cap {N_2[v]}}\mu_i .
\end{aligned}
\]
Multiply by the ordered-pair cost $\widetilde w_u\mu_u\mu_v$ and the indicator of the restrictions on ${\mu_{ju}},{\mu_{jv}}$, and regroup by $i$.
Since $i\in {N_2[j]}\cap {N_2[u]}\cap {N_2[v]}$ is equivalent to $j,u,v\in {N_2[i]}$, this recovers the sum defined in~\eqref{eq07}, namely ${\mathcal D_1}$.
Adding the bounds proves the claim.
\end{proof}
\noindent\textbf{Role.}
Among the scales for which Lemma~\ref{lem17} guarantees the total gain, this lemma selects one with sufficiently small cost in the intermediate range.
To bound ${\mathcal D_2}$, it remains to compare ${\mathcal D_1}$ with the gain from the high-vertex candidates.
This term accounts for a single sampled vertex $i$ hitting both $u,v$.

\begin{lemma}[Complementary masses and the quarter bound for good-neighbor pairs]\label{lem19}
At a prepared state with ${F}>0$ and $\alpha\ge\alpha_{\min}$, all independent sets in the positive support whose sizes satisfy $1\le |A|\le L$ can be assigned intensities simultaneously so that
\[
{b}_i\le2{\rho_w}\mu_i/{\widehat D_i},\qquad B\ge {F}/32,\qquad {\mathcal D_2}\le B/4+19\rho_w^2{\mathcal E_w}+\xi {F} .
\]
\end{lemma}
\begin{proof}
Use the scale selected by Lemma~\ref{lem18} and the intensities constructed in Lemma~\ref{lem17}.
The first two bounds follow from Lemma~\ref{lem17}.
We now bound~\eqref{eq07}.
First consider terms in which the center belongs to the closed neighborhood of at least one endpoint.
If $j\in N[u]$, then $u\in {N_4[j]}$, since $j,u\in {N_2[i]}$ implies $1/4\le \widetilde w_j/\widetilde w_u\le4$.
Also, $v\in {N_2[u]}$ gives $u\in {N_4[v]}$.
For fixed $j,v$, all such $u$ belong to ${N_4[j]}\cap {N_4[v]}$ and their total mass is at most ${\mu_{jv}}<{\xi_s} {\widehat D_j}$.
For $j\in {N_2[i]}$ we have ${\widehat D_j}/{\widehat D_i}\le\sqrt{2{\rho_w}}\le2{\rho_w}$, and for $j,u\in {N_2[i]}$ we have $\widetilde w_j\widetilde w_u\le4\widetilde w_i^2$.
Thus the terms in ${\mathcal D_1}$ satisfying $j\in N[u]$ have total at most
\[
\begin{aligned}
&\frac1{\underline w}\sum_{i\in{V_{\rm h}}}\mu_i 4\widetilde w_i^2\sum_{j,v\in {N_2[i]}}\mu_j\mu_v(2{\rho_w}{\xi_s} {\widehat D_i})
=\frac{8{\rho_w}{\xi_s}}{\underline w}\sum_{i\in{V_{\rm h}}}\mu_i \widetilde w_i^2 \mu({N_2[i]})^2 {\widehat D_i}\\
&\le\frac{8{\rho_w}{\xi_s}}{\underline w}\sum_i\mu_i \widetilde w_i^2 \widehat D_i^3=8{\rho_w}{\xi_s}\sum_i (w_i/{\underline w}) {F_i}\le8\rho_w^2{\xi_s} {F} .
\end{aligned}
\]
The last line uses $\mu({N_2[i]})\le {\widehat D_i}$, $\widetilde w_i^2\widehat D_i^3=w_i^2/{\widehat D_i}$, and $w_i\le {\rho_w}{\underline w}$.
If $j\in N[v]$, fix $j,u$.
Then $v\in {N_4[j]}\cap {N_4[u]}$ and ${\mu_{ju}}<{\xi_s} {\widehat D_j}$.
As before, first use $\widetilde w_j\widetilde w_u\le4\widetilde w_i^2$ and then $\sum_{v\in {N_4[j]}\cap {N_4[u]}}\mu_v={\mu_{ju}}\le2{\rho_w}{\xi_s} {\widehat D_i}$.
The sum of the mass products over the remaining $j,u$ is at most $\mu({N_2[i]})^2$.
This gives the same upper bound $8\rho_w^2{\xi_s} {F}$.
The two cases together contribute at most $16\rho_w^2{\xi_s} {F}$.
Counting a term that satisfies both adjacency conditions twice still gives an upper bound.

\textbf{The quarter coefficient.}
The remaining triples in~\eqref{eq07} satisfy $u\in N[v]$ and $j\notin N[u]\cup N[v]$.
Fix $i$ and $v\in N_2[i]$.
The vertex $u$ lies in $N_2[i]\cap N[v]$, and the center $j$ lies in $N_2[i]\setminus N[v]$.
These two sets partition $N_2[i]$, so their weighted masses sum to $\widetilde\mu(N_2[i])$.
Drop the restriction $j\notin N[u]$ and sum separately over $u$ and $j$.
The arithmetic--geometric mean inequality gives
\[\begin{aligned}
&\sum_{u\in N_2[i]\cap N[v]}\sum_{j\in N_2[i]\setminus N[v]}(\widetilde w_u\mu_u)(\widetilde w_j\mu_j)\\
&\qquad=\widetilde\mu(N_2[i]\cap N[v])\,\widetilde\mu(N_2[i]\setminus N[v])\le\frac{\widetilde\mu(N_2[i])^2}{4}.
\end{aligned}\]
Multiply by $\mu_v$ and sum over $v$.
Since $\sum_{v\in {N_2[i]}}\mu_v=\mu({N_2[i]})$, multiplying by the factor in~\eqref{eq07}, namely $\mu_i/{\underline w}$, bounds the contribution of each high vertex by $\mu_i \mu({N_2[i]}) {\widetilde\mu(N_2[i])}^2/(4{\underline w})$.
Since $w_i=\widetilde w_i\widehat D_i^2\ge \widetilde w_i \mu({N_2[i]})^2$ and ${\widetilde\mu(N_2[i])} \mu({N_2[i]})\le2\widetilde w_i \mu({N_2[i]})^2\le2 w_i\le2{\rho_w}{\underline w}$, we can write
\[
\begin{aligned}
\frac{\mu_i \mu({N_2[i]}) {\widetilde\mu(N_2[i])}^2}{4{\underline w}}-\frac{w_i {b}_i^0}4
&=\frac{\mu_i {\widetilde\mu(N_2[i])}}{4{\underline w}}(\mu({N_2[i]}){\widetilde\mu(N_2[i])}-w_i)\\
&\le\frac{\mu_i{\widetilde\mu(N_2[i])} \mu({N_2[i]})}{4{\underline w}}|{\widetilde\mu(N_2[i])}-\widetilde w_i\mu({N_2[i]})|\\
&\le\frac {\rho_w}2\mu_i|{\widetilde\mu(N_2[i])}-\widetilde w_i\mu({N_2[i]})|.
\end{aligned}
\]
Summing over the high vertices $i$ bounds the right-hand side by ${\rho_w}{\mathcal E_w}$, since
\[
\sum_{i:\,\mu({N_2[i]})\ge {\widehat D_i}/8}\mu_i|{\widetilde\mu(N_2[i])}-\widetilde w_i\mu({N_2[i]})|
\le\sum_i\sum_{j\in {N_2[i]}}\mu_i\mu_j|\widetilde w_j-\widetilde w_i|\le2{\mathcal E_w} .
\]
Here the difference in every diagonal term $j=i$ is zero, and the difference along each other good edge is counted in at most two orientations.
This bound also covers ordered pairs of good neighbors with $u=v$, since the closed neighborhood $N[v]$ contains $v$.
Hence ${\mathcal D_1}\le16\rho_w^2{\xi_s} {F}+\frac14\sum_{i\in{V_{\rm h}}}w_i {b}_i^0+{\rho_w}{\mathcal E_w}$.

\textbf{Combining the terms.}
Substitute the upper bound on ${\mathcal D_1}$ into Lemma~\ref{lem18}.
We have $\frac1{32}\sum_{i\notin{V_{\rm h}}}w_i {b}_i^0+\frac14\sum_{i\in{V_{\rm h}}}w_i {b}_i^0\le B^0/4$ and $18\rho_w^2 {\mathcal E_w}+{\rho_w}{\mathcal E_w}\le19\rho_w^2{\mathcal E_w}$.
By Lemma~\ref{lem17}, $B^0/4\le B/4+3\xi {F}/4096$.
For the remaining coefficients, substitute the parameters of Section~\ref{sec24}.
From ${n_s}\ge1024\rho_w^3/\xi$ we obtain $96\rho_w^3/{n_s}\le96\xi/1024$.
From ${\xi_s}=\xi/(1024\rho_w^3)$ we obtain $16\rho_w^3{\xi_s}=16\xi/1024$ and $16\rho_w^2{\xi_s}=16\xi/(1024{\rho_w})\le16\xi/1024$.
From $s\ge s_1=n_s\ge1024\rho_w^3/\xi$ we obtain $48\rho_w^3/{s}\le48\xi/1024$.
Combining these four terms with the intensity loss gives
\[
\frac{96\rho_w^3}{n_s}+16\rho_w^3{\xi_s}+\frac{48\rho_w^3}{s}+16\rho_w^2{\xi_s}+\frac{3\xi}{4096}
\le\left(\frac{96+16+48+16}{1024}+\frac3{4096}\right)\xi
=\frac{707}{4096}\xi<\xi .
\]
We conclude that ${\mathcal D_2}\le B/4+19\rho_w^2{\mathcal E_w}+\xi {F}$.
\end{proof}
\noindent\textbf{Role.}
The leading term in the cost of simultaneously deleting the endpoints of a good-neighbor pair is at most one quarter of the candidate gain.
Lemma~\ref{lem20} uses this bound to estimate the intensity-weighted sum of the candidates' net gains.
Since ${\rho_{\rm d}}=4-{\varepsilon_0}/8<4$, subtracting the leading term leaves $(1-{\rho_{\rm d}}/4)B$ to cover errors such as ${\mathcal E_w}$ and $\xi {F}$ and ensure that at least one candidate has strictly positive net gain.
\subsection{Net gain from retaining an independent set and termination}

\begin{lemma}[One retention step]\label{lem20}
Fix $\alpha$ and let $\mu'$ be obtained from $\mu$ by setting its coordinates on $H$ to zero. Then ${F}(\mu) - {F}(\mu') \le {\mathcal D}(H)$.
In every prepared state with ${F} > 0$ and $\alpha \ge \alpha_{\min}$, Step~$4$ finds an independent set $A$ satisfying $w(A) > {\rho_{\rm d}}{\mathcal D}(N[A])$.
\end{lemma}

\begin{proof}
\textbf{Change in the potential upon deleting $H$.} Set $\mu'_i=0$ on $H$ and $\mu'_i=\mu_i$ at all other vertices.
Thus the denominator for vertex $i$ decreases from ${\widehat D_i}$ to ${\widehat D_i}-\mu(N[i]\cap H)\ge\alpha>0$.
Bringing the expressions for the old and new denominators to a common denominator gives
\[
\frac{1}{{\widehat D_i}-\mu(N[i]\cap H)}-\frac{{\widehat D_i}+\mu(N[i]\cap H)}{\widehat D_i^2}
=\frac{\mu(N[i]\cap H)^2}{\widehat D_i^2\bigl({\widehat D_i}-\mu(N[i]\cap H)\bigr)}\ge0.
\]
Multiply this inequality by $w_i \mu'_i$. Only indices $i\notin H$ can contribute a nonzero term.
Using $\widetilde w_i=w_i/\widehat D_i^2$ and the symmetry of closed adjacency to interchange the sums gives
\[
\begin{aligned}
{F}(\mu')&\ge\sum_{i\notin H}\widetilde w_i\mu_i\bigl({\widehat D_i}+\mu(N[i]\cap H)\bigr)\\
 &= {F}(\mu)-\sum_{j\in H}\widetilde w_j\mu_j{\widehat D_j} + \sum_{j\in H}\mu_j\sum_{i\in N[j]\setminus H}\widetilde w_i\mu_i\\
 &= {F}(\mu)-\sum_{j\in H}\mu_j\left(\widetilde w_j{\widehat D_j}-\sum_{i\in N[j]}\widetilde w_i\mu_i\right)
       -\sum_{j\in H}\mu_j\sum_{i\in N[j]\cap H}\widetilde w_i\mu_i\\
 &={F}(\mu)-{\mathcal D}(H).
\end{aligned}
\]
The term in parentheses in the penultimate line is $\partial_j$. Interchanging $i,j$ in the last double sum gives precisely the quadratic term in~\eqref{eq04}, including the diagonal terms $i=j$.
\textbf{Intensity-weighted linear cost.}
In a prepared state satisfying the hypotheses, take the intensities from Lemma~\ref{lem19}. Write $\bar h(i)=\sum_Ab_A h_A(i)$ and $\bar h(u,v)=\sum_Ab_A h_A(u)h_A(v)$.
If $i\in N[A]$, then $A$ contains at least one vertex $j\in N[i]$. By the definition of $b_j$ and by~\eqref{eq05} and~\eqref{eq06},
\[
\bar h(i)
\le\sum_{j\in N[i]} b_j
\le 2\rho_w\sum_{j\in N[i]}\frac{\mu_j}{\widehat D_j}.
\]
At each vertex with $\partial_i \ge 0$, equation~\eqref{eq03} gives $\sum_{j\in N[i]} \widetilde w_j\mu_j \le \widetilde w_i {\widehat D_i}$.
Write each factor $\mu_j/\widehat D_j$ in the sum bounding the intensity as $\sqrt{\mu_j}(\sqrt{\mu_j}/\widehat D_j)$.
Applying the Cauchy--Schwarz inequality and using $1/{\widehat D_j}^2=\widetilde w_j/w_j\le \widetilde w_j/{\underline w}$ and $D_i \le {\widehat D_i}$ gives
\[
\bar h(i)^2\le\left(\sum_{j\in N[i]}b_j\right)^2\le4\rho_w^2D_i\sum_{j\in N[i]}\frac{\mu_j}{\widehat D_j^2}
\le\frac{4\rho_w^2}{\underline w}D_i\sum_{j\in N[i]}\widetilde w_j\mu_j
\le\frac{4\rho_w^2}{\underline w}D_i\widetilde w_i {\widehat D_i}\le\frac{4\rho_w^2}{\underline w}w_i\le4\rho_w^3.
\]
Thus, if $\partial_i\ge0$, the total intensity of sets hitting $i$ satisfies $\bar h(i)\le2\rho_w^{3/2}$.
If $\partial_i<0$, the vertex makes a nonpositive contribution to the linear cost.
It follows that
\[
\begin{aligned}
\sum_Ab_A\sum_{i\in N[A]}\mu_i\partial_i
  &=\sum_i\mu_i\partial_i\bar h(i)\\
  &\le 2\rho_w^{3/2}\sum_i\mu_i[\partial_i]_+
   = 2\rho_w^{3/2}(F_{\alpha}+F_-).
\end{aligned}
\]
The last equality uses the identity for the positive parts of the derivatives in Lemma~\ref{lem14}.

\textbf{Intensity-weighted quadratic cost.}
Among the ordered pairs in~\eqref{eq04}, those with $v \in {N_2[u]}$ contribute exactly ${\mathcal D_2}$ from Lemma~\ref{lem19}, including the diagonal terms.
For each remaining unordered edge, denote the endpoint of larger effective weight by $u$ and the other endpoint by $v$, so that $\widetilde w_u > 2\widetilde w_v$.
When $u,v\in N[A]$, the two orientations of this edge together contribute a cost of $\mu_u\mu_v(\widetilde w_u+\widetilde w_v)$.
The intensity of sets hitting both endpoints is at most the intensity of sets hitting $u$, so
\[
\bar h(u,v)
\le\bar h(u)
\le\sum_{i\in N_2[u]}b_i+\sum_{i\in N[u]\setminus N_2[u]}b_i.
\]
For the first sum, $i \in {N_2[u]}$ implies $\widetilde w_i/\widetilde w_u \le 2$, and hence
\[
\frac {\widehat D_u}{\widehat D_i} = \sqrt{\frac {w_u \widetilde w_i}{w_i \widetilde w_u}} \le \sqrt{2{\rho_w}},
\qquad
\sum_{i\in {N_2[u]}}{b}_i \le \frac {2{\rho_w}\sqrt{2{\rho_w}}}{\widehat D_u}\sum_{i\in {N_2[u]}}\mu_i
\le 2{\rho_w}\sqrt{2{\rho_w}} \le 4\rho_w^2 .
\]
Also, $\widetilde w_u > 2\widetilde w_v$ implies $\widetilde w_u+\widetilde w_v \le 3(\widetilde w_u-\widetilde w_v)$, since $3(\widetilde w_u-\widetilde w_v)-(\widetilde w_u+\widetilde w_v) = 2(\widetilde w_u-2\widetilde w_v) > 0$.
We take only one orientation of each bad edge, so the total cost of the first sum over the bad edges is at most
$12\rho_w^2 \sum_{\{u,v\}}\mu_u\mu_v |\widetilde w_u-\widetilde w_v| \le 12\rho_w^2 {\mathcal E_w}$, where the sum runs only over bad edges.

For the second sum, use $\widetilde w_u+\widetilde w_v \le 2\widetilde w_u$.
For a fixed heavier endpoint $u$, the total mass of the lighter endpoints is at most $D_u \le {\widehat D_u}$.
The cost from the second sum is therefore at most $2\sum_u \widetilde w_u\mu_u {\widehat D_u} \sum_{i\in N[u]\setminus {N_2[u]}}{b}_i$.
If $i \in N[u]\setminus {N_2[u]}$, then
\[
\frac {\widetilde w_u {\widehat D_u}}{\widehat D_i}
= \sqrt{\frac {w_u}{w_i}}\sqrt{\widetilde w_u \widetilde w_i}
\le \frac {\sqrt {\rho_w}}2(\widetilde w_u+\widetilde w_i),
\qquad
\widetilde w_u+\widetilde w_i \le 3|\widetilde w_u-\widetilde w_i|.
\]
The latter inequality holds in both orientations of a bad edge.
Substituting ${b}_i \le 2{\rho_w}\mu_i/{\widehat D_i}$ and observing that the double sum below counts each orientation of each bad edge once, we obtain
\[
\begin{aligned}
\sum_u \widetilde w_u\mu_u {\widehat D_u} \sum_{i\in N[u]\setminus {N_2[u]}}{b}_i
&\le 2{\rho_w}\sum_u\sum_{i\in N[u]\setminus {N_2[u]}}\mu_u\mu_i\frac {\widetilde w_u {\widehat D_u}}{\widehat D_i}\\
&\le 3\rho_w^{3/2}\sum_u\sum_{i\in N[u]\setminus {N_2[u]}}\mu_u\mu_i |\widetilde w_u-\widetilde w_i|
\le 6\rho_w^{3/2} {\mathcal E_w} \le 6\rho_w^2 {\mathcal E_w} .
\end{aligned}
\]
Thus the cost from the second sum is at most $12\rho_w^2 {\mathcal E_w}$. Together the two sums contribute at most $24\rho_w^2 {\mathcal E_w}$ over the bad edges.

\textbf{Finding an independent set to retain.}
Combining ${\mathcal D_2} \le B/4 + 19\rho_w^2 {\mathcal E_w} + \xi {F}$ with the three cost bounds just proved gives
\[
\begin{aligned}
\sum_Ab_A{\mathcal D}(N[A])
&\le 2\rho_w^{3/2}({F_{\alpha}}+{F_-}) + B/4 + (19+12+12)\rho_w^2{\mathcal E_w} + \xi {F} ,\\
\sum_Ab_A\bigl[w(A) - {\rho_{\rm d}}{\mathcal D}(N[A])\bigr]
&\ge (1-{\rho_{\rm d}}/4)B - {\rho_{\rm d}}\bigl(43\rho_w^2{\mathcal E_w} + \xi {F} + 2\rho_w^{3/2}({F_{\alpha}}+{F_-})\bigr).
\end{aligned}
\]
Since ${\rho_{\rm d}} = 4-{\varepsilon_0}/8$ and $B \ge {F}/32$, the gain term on the right is at least $({\varepsilon_0}/32)({F}/32)={\varepsilon_0}{F}/1024$.
Lemma~\ref{lem15} gives ${\mathcal E_w} \le \eta {F}$ and ${F_{\alpha}}+{F_-} \le \eta^2 {F}/8$. Substituting ${\rho_{\rm d}}<4$, $\xi={\varepsilon_0}/2^{20}$, and $\eta={\varepsilon_0}/(2^{20}\rho_w^2)$ and bounding each cost term gives
\[
\begin{aligned}
{\rho_{\rm d}}(43\rho_w^2 {\mathcal E_w} + \xi {F}) &\le 4(43\rho_w^2\eta+\xi){F} = \frac {176{\varepsilon_0}}{2^{20}}{F},\\
2{\rho_{\rm d}}\rho_w^{3/2}({F_{\alpha}}+{F_-}) &\le 4\cdot 2\rho_w^{3/2}\cdot\frac {\eta^2 {F}}8
= \frac {{\varepsilon_0}^2}{2^{40}\rho_w^{5/2}}{F} \le \frac {\varepsilon_0}{2^{20}}{F} .
\end{aligned}
\]
The last step uses ${\rho_w} \ge 1$ and ${\varepsilon_0} \le 1$.
Since $177/2^{20} < 1/2048$, the intensity-weighted sum of the net gains exceeds ${\varepsilon_0}{F}/1024-{\varepsilon_0}{F}/2048>0$.
All intensities are nonnegative, so at least one candidate $A$ satisfies $b_A > 0$ and $w(A)-{\rho_{\rm d}}{\mathcal D}(N[A])>0$.
The set $A$ is nonempty and independent and has size at most $L$.
If $i\in A$, then $0<b_A \le {b}_i \le 2{\rho_w}\mu_i/{\widehat D_i}$, so $\mu_i>0$.
Step~$4$ enumerates all candidates and therefore examines such a set $A$.
\end{proof}

\noindent\textbf{Role.}
Step~$4$ can find an independent set that satisfies the retention condition.
This set lies in the current positive support and can therefore be added to ${I_{\rm k}}$.
Let $\mu'$ denote the marginals after deleting $N[A]$. The change in the total potential in this iteration satisfies
\[
\bigl[w({I_{\rm k}}\cup A)+{\rho_{\rm d}}{F}(\mu')\bigr]-\bigl[w({I_{\rm k}})+{\rho_{\rm d}}{F}(\mu)\bigr]
\ge w(A)-{\rho_{\rm d}}{\mathcal D}(N[A])>0 .
\]
The algorithm can continue to retain independent sets within the same weight block. At each step the positive support is disjoint from all previously retained vertices and their neighbors.

\begin{lemma}[Number of iterations]\label{lem21}
In any weight block with initial potential ${F_0}>0$, the number of offset halvings and the number of coordinate reductions are each bounded by a constant depending only on ${\varepsilon_0}$.
Throughout the algorithm, $\alpha\ge\alpha_{\min}$. The number of retention steps is at most the number of vertices in the block, and each iteration uses $n^{O_\varepsilon(1)}$ exact arithmetic operations and comparisons.
If the input weights are binary-encoded rationals, all branch conditions can also be evaluated with bit complexity polynomial in the input length.
\end{lemma}
\begin{proof}
\textbf{Total potential before termination.} Write $\Phi=w({I_{\rm k}})+{\rho_{\rm d}}{F}$. Initially, $\Phi={\rho_{\rm d}}{F_0}$.
Consider a finite sequence of iterations starting from the initial state in which each retention step that is reached finds a qualifying independent set.
Steps~$2$ and~$3$ leave ${I_{\rm k}}$ unchanged and both strictly increase ${F}$ by Lemmas~\ref{lem13} and~\ref{lem14}, respectively.
By Lemma~\ref{lem20}, Step~$4$ increases $\Phi$ by at least $w(A)-{\rho_{\rm d}}{\mathcal D}(N[A])>0$. It follows that $\Phi\ge {\rho_{\rm d}}{F_0}$.
Each retention step sets at least one positive marginal to zero, where it remains. Thus the block admits at most $|{V_t}|\le n$ retention steps.
At every state that has yet to meet the stopping condition, $w({I_{\rm k}})+{F}<{\rho_{\rm s}} {F_0}$. Hence
\[
\begin{aligned}
({\rho_{\rm d}}-1){F}&=\Phi-(w({I_{\rm k}})+{F})>({\rho_{\rm d}}-{\rho_{\rm s}}){F_0}={\varepsilon_0}{F_0}/8,\\
\Phi&=w({I_{\rm k}})+{\rho_{\rm d}}{F}\le {\rho_{\rm d}}(w({I_{\rm k}})+{F})<{\rho_{\rm d}}{\rho_{\rm s}}{F_0}<16{F_0} .
\end{aligned}
\]
Since $0<{\rho_{\rm d}}-1<4$, we have ${F}>{\varepsilon_0}{F_0}/32$. This lets us express an increase relative to the current ${F}$ as an increase relative to the fixed initial value ${F_0}$.

\textbf{A lower bound on the offset.} Let $F'$ and $\Phi'$ be the respective potentials after one update. The algorithm halves the offset only when ${F_{\alpha}}>{\tau} {F}$. By Lemma~\ref{lem13}, this step increases the total potential by $\Phi'-\Phi={\rho_{\rm d}}(F'-F)\ge {\rho_{\rm d}}{F_{\alpha}}/2>{\tau} {\varepsilon_0} {F_0}/64$.
If the algorithm has yet to stop after $n'_{\alpha}$ halvings, then, since no other step decreases the total potential,
\[
n'_{\alpha}\frac{{\tau} {\varepsilon_0} {F_0}}{64}\le\Phi-{\rho_{\rm d}}{F_0}<16{F_0},\qquad n'_{\alpha}<\frac{2^{10}}{{\tau} {\varepsilon_0}}.
\]
Counting a possible final halving that first meets the stopping condition, the number of halvings is at most $1+\lceil 2^{10}/({\tau} {\varepsilon_0})\rceil\le {n_{\alpha}}$.
We now argue inductively from the initial state. If all previous steps succeed, then ${F}>0$ at each state where the algorithm has yet to stop. As long as $\alpha\ge\alpha_{\min}$, Lemma~\ref{lem20} guarantees an independent set satisfying the retention condition.
Suppose a halving first gives $\alpha<\alpha_{\min}$. Every retention step up to this point succeeded, so the bound on the number of halvings applies.
After at most ${n_{\alpha}}$ halvings, however, we still have $\alpha\ge({\varepsilon_0}/64)2^{-{n_{\alpha}}}=2\alpha_{\min}>\alpha_{\min}$, a contradiction.
The lower bound therefore holds at every reachable state, and Step~$4$ always has a valid choice.

\textbf{Number of coordinate reductions.} Throughout the algorithm, ${\Lambda}$ is bounded above by the constant ${\Lambda}_{\max}=1+\lceil\log_2(4{\rho_w}/\alpha_{\min}^2)\rceil$.
When Step~$3$ is triggered, ${F_-}>\eta^2 {F}/(16{\Lambda})$, and Lemma~\ref{lem14} gives
\[
F'-F\ge\frac{{F_-}^2}{16{F}}>\frac{\eta^4 {F}}{16^3{\Lambda}^2}\ge\frac{\eta^4{F}}{2^{12}{\Lambda}_{\max}^2}.
\]
Multiplying by ${\rho_{\rm d}}>1$ and using ${F}>{\varepsilon_0}{F_0}/32$ gives $\Phi'-\Phi>{\varepsilon_0}\eta^4 {F_0}/(2^{17}{\Lambda}_{\max}^2)$ at every such step.
Before termination the total increase satisfies $\Phi-{\rho_{\rm d}}{F_0}<16{F_0}$. Dividing by the last lower bound shows that fewer than $2^{21}{\Lambda}_{\max}^2/({\varepsilon_0}\eta^4)$ such updates have occurred.
Including the last update if it first meets the stopping condition, the number of coordinate reductions is at most $1+\lceil 2^{21}{\Lambda}_{\max}^2/({\varepsilon_0}\eta^4)\rceil$.
This bound and ${n_{\alpha}}$ depend only on ${\varepsilon_0}$. At each state before termination one of Steps~$2$, $3$, and~$4$ can be performed. The sum of the bounds on their numbers of executions is finite, so the algorithm eventually returns in Step~$1$.
\par\noindent\textbf{Evaluating the branch conditions.}
Lemma~\ref{lem08} gives an optimal basic solution.
The constraint matrix and right-hand side of the configuration LP are integral, so the total binary encoding length of the initial marginals and configuration probabilities is $(n+1)^{O_\varepsilon(1)}$, even for real objective weights.
When Step~$3$ is triggered, the lower bound on the step size in Lemma~\ref{lem14} gives
\[
\beta\ge\frac {F_-}{8{F}}>\frac{\eta^2}{128{\Lambda}}\ge\frac{\eta^2}{128{\Lambda}_{\max}}.
\]
Since $\beta$ is a nonpositive integer power of $2$, $1/\beta$ is a positive integer less than $128{\Lambda}_{\max}/\eta^2$.
Starting at $1$, we successively halve and compare with ${F_-}/(4{F})$. The number of comparisons depends only on ${\varepsilon_0}$.
Similarly, starting at $1$, we double and compare with $4{\rho_w}/\alpha^2$ to compute ${\Lambda}$ in a number of steps bounded in terms of ${\Lambda}_{\max}$.
Every positive marginal equals its initial value times a product of factors $1-\beta$. Both the number of factors and their bit lengths depend only on ${\varepsilon_0}$.
Retention only sets coordinates to zero, and the offset is halved at most ${n_{\alpha}}$ times, so the encoding length of $\mu,\alpha$ remains polynomial.

If explicit configuration distributions compatible with the current marginals are needed, apply the threshold thinning of Lemma~\ref{lem07}.
For a coordinate with positive initial marginal, use the ratio of the current marginal to the initial one as its threshold. Use zero for every other coordinate.
Sorting these thresholds within an initial configuration yields at most $L+1$ intervals.
The probability of each new entry is the probability of the initial entry times the length of the corresponding interval. Sum the probabilities of identical configurations.
This computation requires only one pass through the initial entries.

In each iteration, recompute the quantities in~\eqref{eq02} and~\eqref{eq03} and, for each given $A$, the cost ${\mathcal D}(N[A])$ from the original weights and the current marginals.
These expressions use a fixed number of layers of arithmetic operations and comparisons, with only polynomially many summands at each layer.
The retention step enumerates at most $\sum_{r=1}^{\min(L,|V_t|)}\binom{|V_t|}r$ candidates.
For fixed ${\varepsilon_0}$, $L$ is constant, and the independence and net gain of each candidate can be checked in polynomially many operations.
The sampling intensities in Lemma~\ref{lem19} are used only to prove the existence of an independent set that can be retained.

If the input weights are binary-encoded rationals, the branch conditions can be evaluated using exact fractions.
When the product of the denominators is used as a common denominator, its bit length is at most the sum of their bit lengths.
The resulting numerator is the sum of the rescaled numerators. Its bit length is at most the total bit length of the original numerators and denominators plus the bit length of the number of terms.
Multiplication and division of fractions require only products of the appropriate numerators and denominators, so after a fixed number of layers the bit lengths remain polynomial in the input length.
Each iteration starts again from the original weights and the bounded-length values $\mu,\alpha$. Thus additional iterations do not compound the bit lengths of the intermediate quantities.\end{proof}

\noindent\textbf{Role.} Lemma~\ref{lem20} identifies when an independent set can be retained.
The present lemma shows that the required lower bound on the offset always holds and that the block reaches the stopping condition.
Lemma~\ref{lem11} can then convert the remaining potential into actual weight.

\subsection{Combining the weights from all blocks}\label{sec34}
\begin{corollary}[A single weight block]\label{bandguarantee}
Let $V_t$ be the set of surviving vertices with positive initial marginal when the algorithm starts processing the current block, and let $Z_t=\sum_{i\in V_t}w_i\mu_i^0$.
The independent set $I_t$ returned for this block has weight at least $(4-{\varepsilon_0}/2)Z_t$.
\end{corollary}
\begin{proof}
If $Z_t=0$, then $w_i>0$ and $\mu_i^0\ge0$ imply that every surviving vertex has marginal zero. Hence ${F_0}=0$, and the algorithm can return the empty set.
Suppose $Z_t>0$. The initial closed-neighborhood masses satisfy $\mu^0(N_G[i]\cap V_t)\le\mu^0(N_G[i])\le1$.
Using the initial offset ${\varepsilon_0}/64$ gives
\[
{F_0}=\sum_{i\in V_t}\frac{w_i\mu_i^0}{\mu^0(N_G[i]\cap V_t)+{\varepsilon_0}/64}
\ge\sum_{i\in V_t}\frac{w_i\mu_i^0}{1+{\varepsilon_0}/64}
=\frac{Z_t}{1+{\varepsilon_0}/64}>0.
\]
Lemmas~\ref{lem13} and~\ref{lem14} give the increases in Steps~$2$ and~$3$, respectively.
If the algorithm has yet to stop and neither step is triggered, the offset lies in the range established in Lemma~\ref{lem21}. Step~$4$ then finds an independent set to retain by Lemma~\ref{lem20}.
Lemma~\ref{lem21} guarantees that after finitely many steps $w({I_{\rm k}})+{F}\ge {\rho_{\rm s}}{F_0}$.
Lemma~\ref{lem11} produces an independent set of weight at least ${F}$ that can be added to ${I_{\rm k}}$. Therefore $w(I_t)\ge {\rho_{\rm s}}{F_0}$.
Substituting ${\rho_{\rm s}}=4-{\varepsilon_0}/4$ gives
\[
{\rho_{\rm s}}-(4-{\varepsilon_0}/2)(1+{\varepsilon_0}/64)
=4-{\varepsilon_0}/4-(4-{\varepsilon_0}/2+{\varepsilon_0}/16-{\varepsilon_0}^2/128)=3{\varepsilon_0}/16+{\varepsilon_0}^2/128>0.
\]
Thus $w(I_t)\ge {\rho_{\rm s}}Z_t/(1+{\varepsilon_0}/64)\ge(4-{\varepsilon_0}/2)Z_t$.
\end{proof}
\noindent\textbf{Role.} The guarantee counts vertices that survive until their block is processed.
When combining the blocks, we must also account for vertices deleted by earlier blocks.

\begin{lemma}[Combining the weight blocks]\label{joinbands}\label{lem23}
Let $I_{\rm LP}=\bigcup_t I_t$ be the union of the outputs from the blocks and let $Z=\sum_i w_i\mu_i^0$ be the optimum of the configuration LP before layers are skipped.
Then $I_{\rm LP}$ is a packing and $w(I_{\rm LP})\ge(4-{\varepsilon_0})Z$.
\end{lemma}
\begin{proof}
First consider the loss from skipping layers. Fix a weight group in Definition~\ref{def09}.
Over all ${n_+}+{n_-}$ shifts, the index of a vertex's layer relative to the starting layer takes each residue in $0,\ldots,{n_+}+{n_-}-1$ exactly once. Of these residues, ${n_+}$ correspond to retained layers.
Thus the fractional contribution $w_i\mu_i^0$ of the vertex is counted exactly ${n_+}$ times.
The shift maximizing the retained fractional value preserves at least a fraction ${n_+}/({n_+}+{n_-})$ of the total fractional value of the group.
Since the total fractional value summed over the groups is $Z$, the loss from skipping layers is at most ${n_-}Z/({n_+}+{n_-})$.

Each block returns an independent set. After processing a block, the algorithm deletes from later blocks every vertex that conflicts with its output.
Thus the outputs of distinct blocks are also mutually compatible, and their union $I_{\rm LP}$ is a packing.
Charge each vertex $j$ in a retained layer that is deleted before its block is processed to the output vertex $i$ that first deletes it.
If several vertices in the same block qualify, choose the one with smallest input index.
Let $H_i$ be the set of vertices charged to output vertex $i$ and fix $j\in H_i$.
If $j$ and $i$ lie in the same group, then at least $n_-$ layers separate the block containing $j$ from the earlier block containing $i$.
If the lower weight bound of the block containing $i$ is ${\underline w}$, then $w_i\ge {\underline w}$ and $w_j<2^{-{n_-}}{\underline w}\le2^{-{n_-}}w_i$.
If $j$ belongs to a lower group, the ratio of some two consecutive input weights between the two groups exceeds $2^{n_-}$, so again $w_j<2^{-{n_-}}w_i$.
Since $H_i\subseteq N_G[i]$, the total initial fractional weight of these vertices satisfies
\[
\sum_{j\in H_i} w_j\mu_j^0\le 2^{-n_-}w_i\,\mu^0(N_G[i])\le 2^{-n_-}w_i.
\]
Each vertex deleted early is charged to exactly one output vertex. Summing over $i\in I_{\rm LP}$ bounds the loss from deletions across blocks by $2^{-n_-}w(I_{\rm LP})$.
The vertices of positive initial marginal in the retained layers either survive until their block is processed or are deleted early. Vertices with zero initial marginal contribute zero.
The sum of the surviving fractional values at the start of the respective blocks is therefore at least ${n_+}Z/({n_+}+{n_-})-2^{-{n_-}}w(I_{\rm LP})$.

Write $\rho_{\rm b}=4-{\varepsilon_0}/2$ for the following calculation. Applying Corollary~\ref{bandguarantee} to each block and summing gives
\[
w(I_{\rm LP})\ge \rho_{\rm b}
\left(\frac{n_+}{n_++n_-}Z-2^{-n_-}w(I_{\rm LP})\right).
\]
Rearranging and substituting $n_-/n_+\le {\varepsilon_0}/64$ and $2^{-n_-}\le {\varepsilon_0}/64$ yields
\[
w(I_{\rm LP})\ge
\frac{\rho_{\rm b}Z}{(1+n_-/n_+)(1+\rho_{\rm b}2^{-n_-})}
\ge\frac{\rho_{\rm b}Z}{(1+{\varepsilon_0}/64)(1+4{\varepsilon_0}/64)}.
\]
Apply $1/(1+x)\ge 1-x$ to each of the two denominator factors.
Since $0<{\varepsilon_0}\le1$, both resulting lower bounds are nonnegative. Multiplying them gives
\[
w(I_{\rm LP})\ge \rho_{\rm b}(1-5{\varepsilon_0}/64)Z
\ge (4-13{\varepsilon_0}/16)Z\ge(4-{\varepsilon_0})Z.
\]
\end{proof}
\noindent\textbf{Role.} Averaging over shifts bounds the loss from skipping layers. The ${n_-}$ layers separating successive blocks in the same group bound the loss from deletions across blocks.
After accounting for both losses, we can compare the total output weight directly with the global fractional value $Z$.

\begin{corollary}[Guarantee for large effective rank]\label{largerank}\label{cor24}
When $K\ge L$, the algorithm returns a packing $I_{\rm out}$ satisfying ${\rm OPT}\le Kw(I_{\rm out})/(4-{\varepsilon_0})\le(1/4+\varepsilon)Kw(I_{\rm out})$.
For every fixed $\varepsilon$, the algorithm runs in polynomial time.
\end{corollary}
\begin{proof}
Lemma~\ref{lem08} computes optimal marginals $\mu^0$, and Lemma~\ref{lem06} gives $Z\ge{\rm OPT}/K$.
Substituting into Lemma~\ref{joinbands} gives $w(I_{\rm LP})\ge (4-{\varepsilon_0})Z\ge (4-{\varepsilon_0}){\rm OPT}/K$. The final output $I_{\rm out}$ satisfies $w(I_{\rm out})\ge w(I_{\rm LP})$.
When only the conflict graph is given, this follows by taking the heavier of the rounded and greedy solutions.
Multiplying by $K/(4-{\varepsilon_0})>0$ gives the first guarantee.
For the second, ${\varepsilon_0}\le1/16$ and ${\varepsilon_0}\le\varepsilon/2$ imply
\[
\frac1{4-{\varepsilon_0}}-\frac14=\frac{4-(4-{\varepsilon_0})}{4(4-{\varepsilon_0})}=\frac {\varepsilon_0}{4(4-{\varepsilon_0})}
\le\frac {\varepsilon_0}{12}\le\frac{\varepsilon}{24}<\varepsilon.
\]
For fixed $\varepsilon$, the parameters ${\varepsilon_0},L,{n_+},{n_-}$ are constants.
Sorting takes $O(n\log(n+1))$ comparisons.
Within each group, consecutive weights differ by a factor of at most $2^{n_-}$. For a group of $n_{\rm g}$ vertices, at most ${n_-}(n_{\rm g}-1)+1$ successive doublings suffice to locate all nonempty layers.
This requires $O({n_-}n)$ doublings across all groups. Trying all ${n_+}+{n_-}$ shifts in each group yields at most $n$ nonempty retained blocks in total for the chosen shifts.
Each block requires at most $n+O_\varepsilon(1)$ updates, and each retention step enumerates at most $\sum_{r=1}^{\min(L,n)}\binom nr\le\sum_{r=1}^L n^r\le Ln^L$ candidates.
Each candidate requires checking at most $\binom L2$ vertex pairs for independence, and each evaluation of~\eqref{eq04} sums at most $n+n^2$ terms.
Lemma~\ref{lem08} bounds the operations for the configuration LP, and Lemma~\ref{lem21} bounds the cost of each iteration. The total number of operations is $(n+1)^{O_\varepsilon(1)}$, independent of the magnitudes and ratios of the input weights.
For binary-encoded rational input weights, the layer boundaries of a group are input weights multiplied by powers of $2$ with exponents bounded by $O_\varepsilon(n+{n_+}+{n_-})$. They therefore have polynomial bit length.
Together with the bit-length bounds for rational inputs in these two lemmas, this gives polynomial bit complexity in the Turing model.
\end{proof}
\noindent\textbf{Role.} This corollary converts the gain over the fractional value $Z$ across all blocks into an approximation guarantee relative to an optimal packing of the input instance.

\begin{proof}[Proof of Theorem~\ref{thm02}]
If $n=1$, then $w_1>0$, so choosing $C_1$ attains the optimum $w_1$ in a constant number of operations.
Now assume $n\ge2$ and let $I_{\rm out}$ be the output packing.
If $K\ge L$, then Corollary~\ref{largerank} and $K\le k$ give
\[
{\rm OPT}\le\frac K{4-{\varepsilon_0}}\,w(I_{\rm out})\le(1/4+\varepsilon)K\,w(I_{\rm out})\le(1/4+\varepsilon)k\,w(I_{\rm out}).
\]
If $K<L$, then Lemma~\ref{lem04} and $K\le L-1$ give ${\rm OPT}\le K w(I_{\rm out})\le(L-1)w(I_{\rm out})$.
In either case, the claimed bound ${\rm OPT}\le((1/4+\varepsilon)k+L)w(I_{\rm out})$ holds.
When only the conflict graph is given, we run both methods and return a packing at least as heavy as the one produced by the applicable branch.

Given the conflict graph, the greedy algorithm sorts the vertices and successively deletes closed neighborhoods. Corollary~\ref{largerank} bounds the number of operations in the large-rank branch.
For fixed $\varepsilon$ and every $n\ge2$, the total is $n^{O_\varepsilon(1)}$ exact arithmetic operations and comparisons.
If adjacency is given by set-intersection queries, one query for each pair of distinct sets suffices to construct the conflict graph.
When the input lists each set element by element, the time to construct the graph is additional.
For binary-encoded rational weights, the bit-complexity bound in Corollary~\ref{largerank} and the polynomial bit cost of the rational comparisons in the greedy algorithm give a polynomial-time algorithm in the Turing model.
\end{proof}

\begin{proof}[Proof of the corollary on graphs with a forbidden induced star]
In a graph with one vertex, choosing that vertex is optimal.
Consider a graph with at least two vertices, and fix a maximum-weight independent set $I^\star$.
Each closed neighborhood contains at most $k$ vertices of $I^\star$. If the center belongs to $I^\star$, the center is the only vertex in the intersection. Otherwise any $k+1$ vertices of the intersection together with the center would induce the forbidden star.
Reserve $\max\{k,L\}$ positions in each closed neighborhood.
Place each vertex of $I^\star$ in the closed neighborhood in its own position, leave the remaining positions empty, and choose $L$ distinct positions uniformly at random.
Every optimal vertex has selection probability $L/\max\{k,L\}$ in each row containing it, so the optimum of the configuration LP is at least ${\rm OPT}/\max\{k,L\}$.
By Lemma~\ref{lem23}, the output weight is at least $4-{\varepsilon_0}$ times this fractional value, giving an approximation factor of at most $\max\{k,L\}/(4-{\varepsilon_0})$.
Here ${\varepsilon_0}$ is the parameter chosen in Section~\ref{sec02} as a function of $\varepsilon$.
If $k\ge L$, the coefficient estimate in the proof of Corollary~\ref{cor24} gives $k/(4-{\varepsilon_0})\le(1/4+\varepsilon)k$.
If $k<L$, then $4-{\varepsilon_0}>1$ implies $L/(4-{\varepsilon_0})<L$. Both cases give the claimed guarantee.
The algorithm uses only adjacency information. Its running time is bounded as in the proofs of Corollary~\ref{cor24} and Theorem~\ref{thm02}.
\end{proof}

\section{Lower bounds}\label{sec04}
We consider unit-weight $k$-dimensional matching in the standard Turing model.
Each set contains exactly $k$ elements, so the resulting hardness also holds for weighted $k$-set packing.

\subsection{Lower bounds for \texorpdfstring{$k$}{k}-dimensional matching and the source problem}\label{sec41}
\begin{definition}\label{def25}
In \textbf{$k$-dimensional matching}, the ground set is partitioned into $k$ disjoint parts, and each input set contains exactly one element from each part and has weight $1$.
The size of a matching is the number of sets it contains.
For $\rho\ge 1$, a $\rho$-approximation algorithm must return a matching of size at least $ {\rm OPT}/\rho$.
A randomized algorithm must achieve this guarantee on every input with probability at least $2/3$.
\end{definition}
Both reductions start from a gap version of the binary constraint satisfaction problem (2-CSP) on biregular bipartite graphs.
The reductions first make several copies of each test and then represent each label pair it accepts by a set.
Let $E_0$ denote the set of test edges in the source instance and $\Delta$ the number of indices available to each variable copy.
In the randomized reduction, each source test has $\Delta$ copies.
For an arbitrarily small constant $\zeta>0$, at least $(1-\zeta)\Delta |E_0|$ test copies can pass simultaneously in a YES instance.
In a NO instance, with probability at least $5/6$, the chosen assignment of test copies to indices allows at most $2(1+\zeta)|E_0|$ test copies to pass under any labeling.
The ratio of the two bounds is $(1-\zeta)\Delta/[2(1+\zeta)]$.
The randomized reduction uses one coordinate block per endpoint, so $\Delta\sim k/2$, and the leading coefficient of the lower bound can be arbitrarily close to $1/4$.
The deterministic reduction uses two coordinate blocks per endpoint and permits deterministic verification of the assignment of indices at each variable.
In terms of the number of indices per copy, the ratio of the bounds is again close to $\Delta/2$, but now $\Delta\sim k/4$, giving a leading coefficient close to $1/8$.

\begin{theorem}\label{thm26}
Assume $ {\rm NP}\ne{\rm ZPP}$.
For every fixed $0<\varepsilon_{\rm h}<1$ and every sufficiently large fixed integer $k$, unit-weight $k$-dimensional matching admits no deterministic polynomial-time algorithm with approximation factor $(1-\varepsilon_{\rm h})k/4$.
\end{theorem}
\begin{theorem}[Lower bound for randomized approximation algorithms]\label{thm27}
Assume $ {\rm NP}\ne{\rm RP}$.
For every fixed $0<\varepsilon_{\rm h}<1$ and every sufficiently large fixed integer $k$, unit-weight $k$-dimensional matching admits no randomized polynomial-time algorithm that, on every input, has probability at least $2/3$ of achieving approximation factor $(1-\varepsilon_{\rm h})k/4$.
\end{theorem}
\begin{theorem}\label{thm28}
Assume $ {\rm P}\ne{\rm NP}$.
For every fixed $0<\varepsilon_{\rm h}<1$ and every sufficiently large fixed integer $k$, unit-weight $k$-dimensional matching admits no deterministic polynomial-time algorithm with approximation factor $(1-\varepsilon_{\rm h})k/8$.
\end{theorem}
\begin{corollary}\label{cor29}
The three lower bounds in Theorems~\ref{thm26}, \ref{thm27}, and~\ref{thm28} all hold for weighted $k$-set packing.
\end{corollary}
\begin{proof}
If a matching instance has no input tuples, the empty matching is optimal.
If there is at least one tuple, write each $k$-tuple as the set of its $k$ coordinate vertices and give it weight $1$.
The resulting packing instance satisfies $n\ge 1$.
Matchings and packings are in one-to-one correspondence, with matching size equal to packing weight.
\end{proof}
\paragraph{2-CSP on biregular bipartite graphs}
The input is a bipartite graph with edge set $E_0$, in which each vertex is a variable and each edge is a test.
Parallel edges count as distinct tests.
All left vertices have the same degree, and all right vertices have the same degree.
The label of each variable is an element $q\in[Q]=\{1,\ldots,Q\}$.
Each test explicitly lists the ordered label pairs it accepts, with the first label at its left endpoint and the second at its right endpoint.
A labeling satisfies the test if the labels at its endpoints form one of these pairs.
The objective is to choose one label for each variable to maximize the number of satisfied tests.
Fix a rational $0<\zeta<1/10$ and let $\sigma=Q^{-1+\zeta/8}$.
Minzer and Zheng proved that, for every sufficiently large $Q$, it is $ {\rm NP}$-hard to distinguish the following cases~\cite[Theorem~7.2]{MZ24}.
\begin{itemize}
\item \textbf{YES.} Some labeling satisfies at least $(1-\zeta)|E_0|$ tests.
\item \textbf{NO.} Every labeling satisfies at most $\sigma |E_0|$ tests.
\end{itemize}
The degrees on the two sides depend only on $Q,\zeta$.

\subsection{Encoding tests as \texorpdfstring{$k$}{k}-element sets}\label{sec42}
We follow Lee, Svensson, and Thiery in encoding labels by coordinate blocks~\cite[Section~3]{LST25}.
Each label pair accepted by a test corresponds to a $k$-element set.
Test copies incident to the same variable copy use distinct indices.
The following encoding allows different indices to use the same label and makes tests using different labels conflict.

\begin{lemma}[Encoding the labels of a variable]\label{lem30}
Fix $\zeta$ as above and the number $n_{\rm b}\in\{2,4\}$ of coordinate blocks.
For every sufficiently large $k$, there is an encoding with $\Delta=(1-o(1))k/n_{\rm b}$ indices and $Q\ge \Delta^{64/\zeta^2}$ labels.
For each index, each label corresponds to a set containing one element from each of $n_{\rm r}\le k/n_{\rm b}$ coordinate parts.
Sets for the same label at different indices are disjoint, and any two sets for different labels intersect.
For fixed $k$, these sets can be constructed deterministically.
\end{lemma}
\begin{proof}
For a prime $p$, we recursively construct linear maps over the finite field $\mathbb F_p$.
At level $\omega$ the maps have the form $\psi\colon\mathbb F_p^{2^\omega}\to\mathbb F_p^{\omega+1}$.
We require that, for every nonzero vector $\boldsymbol v$, as $\psi$ ranges over the maps at this level, $\psi\boldsymbol v$ ranges over all of $\mathbb F_p^{\omega+1}$.
At level $0$, take the maps $q\mapsto c_{\rm f}q$, where $c_{\rm f}\in\mathbb F_p$.
This step uses the affine-line encoding of Lee, Svensson, and Thiery~\cite[Claim~3.3]{LST25}.

To pass from level $\omega$ to the next, replace the domain by its Cartesian square and add one coordinate to the codomain.
For $\boldsymbol y\in\mathbb F_p^{\omega+1}$, let $\operatorname{rot}(\boldsymbol y)=(0,y_2,\ldots,y_{\omega+1},y_1)$.
At level $0$ the middle sequence of coordinates is empty, so $\operatorname{rot}(\boldsymbol y)=(0,y_1)$.
For each map $\psi$ at the current level, add $p+3$ maps at the next level whose values at $(\boldsymbol u,\boldsymbol v)$ are
\[
\begin{gathered}
\bigl(\psi(\boldsymbol u+c_{\rm f}\boldsymbol v),\,c_{\rm f}(\psi(\boldsymbol u+c_{\rm f}\boldsymbol v))_1\bigr)
       \quad(c_{\rm f}\in\mathbb F_p),\\
\bigl(\psi\boldsymbol v,-(\psi\boldsymbol u)_1\bigr),\qquad
 \operatorname{rot}(\psi\boldsymbol u),\qquad \operatorname{rot}(\psi\boldsymbol v).
\end{gathered}
\]
Fix $(\boldsymbol u,\boldsymbol v)\ne(0,0)$ and a target $(\boldsymbol y,y_*)\in\mathbb F_p^{\omega+1}\times\mathbb F_p$.
If $y_1=0$, then by the induction hypothesis some $\psi$ maps a nonzero vector among $\boldsymbol u,\boldsymbol v$ to $(y_*,y_2,\ldots,y_{\omega+1})$.
Thus one of the last two maps outputs $(0,y_2,\ldots,y_{\omega+1},y_*)=(\boldsymbol y,y_*)$.
If $y_1\ne0$, take $c_{\rm f}=y_*/y_1$.
If $\boldsymbol u+c_{\rm f}\boldsymbol v\ne0$, choose $\psi$ so that $\psi(\boldsymbol u+c_{\rm f}\boldsymbol v)=\boldsymbol y$.
Then the corresponding map of the first form takes the value $(\boldsymbol y,c_{\rm f}y_1)=(\boldsymbol y,y_*)$.
If $\boldsymbol u+c_{\rm f}\boldsymbol v=0$, then $\boldsymbol v\ne0$ and $\boldsymbol u=-c_{\rm f}\boldsymbol v$.
Choose the map so that $\psi\boldsymbol v=\boldsymbol y$.
Then $(\psi\boldsymbol v,-(\psi\boldsymbol u)_1)=(\boldsymbol y,c_{\rm f}y_1)=(\boldsymbol y,y_*)$.

At level $\omega$, use the vectors of $\mathbb F_p^{2^\omega}$, of which there are $Q=p^{2^\omega}$, as labels, and the vectors of $\mathbb F_p^{\omega+1}$, of which there are $\Delta=p^{\omega+1}$, as indices.
There are $n_{\rm r}=p(p+3)^\omega$ rows, one per map.
Write $\psi_j$ for the map in row $j$.
The row indices are distinct even when the maps coincide.
The set for label $q$ at index $\boldsymbol{\iota}$ takes from row $j$ the element $(j,\boldsymbol{\iota}+\psi_j q)$.
For distinct labels $q,q'$ and arbitrary indices $\boldsymbol{\iota},\boldsymbol{\iota}'$, there is a row in which $\psi_j(q-q')=\boldsymbol{\iota}'-\boldsymbol{\iota}$, and the two sets intersect in that row.
For the same label at different indices, the sets take different elements in every row.

Choose $\omega$ so that $2^{\omega}>(64/\zeta^2)(\omega+1)$.
Then $Q\ge \Delta^{64/\zeta^2}$.
Any other prescribed positive constant exponent can likewise be attained by increasing $\omega$.
Among the primes satisfying $n_{\rm b}p(p+3)^{\omega}\le k$, take the largest and denote it by $p$.
By the prime number theorem, the ratio of consecutive primes tends to $1$, so for fixed $n_{\rm b},\omega$ we have $n_{\rm b}n_{\rm r}\sim k$.
Moreover, $n_{\rm r}/\Delta=(1+3/p)^{\omega}\to 1$, hence $\Delta\sim k/n_{\rm b}$.
\end{proof}
\paragraph{Constructing the matching instance}
Make the same number of copies of every original test.
Put $[Q]$ in one-to-one correspondence with the label vectors of Lemma~\ref{lem30}.
For every original test joining $u,v$ and every copy of that test, assign each position of the copy to a variable copy and an index within it.
If $n_{\rm b}=2$, the two positions belong respectively to $u,v$.
If $n_{\rm b}=4$, the four positions belong in order to $u,u,v,v$, each from a different group of variable copies.
Each index of each variable copy is assigned to exactly one test copy.
The next two subsections construct the two assignments of indices.

For each position, introduce a separate collection of $n_{\rm r}$ coordinate parts, one for each of the $n_{\rm r}$ rows of the encoding.
If position $j_{\rm b}$ ($1\le j_{\rm b}\le n_{\rm b}$) of a test copy is assigned to variable copy $\widehat v$ at index $\boldsymbol{\iota}$ and uses label $q$, its row $j$ takes the element $(j_{\rm b},\widehat v,j,\boldsymbol{\iota}+\psi_j q)$.
For each allowed label pair $(q,q')$, use the labels $(q,q')$ in the two coordinate blocks or $(q,q,q',q')$ in the four coordinate blocks, in the indicated order.
Take the union of the encoding blocks at the different positions.
In each of the remaining $k-n_{\rm b}n_{\rm r}$ coordinate parts, allocate one private element to this test copy and add it to every candidate set for the copy.
Each set thus takes exactly one element from each coordinate part and has weight $1$.
Each test copy produces at most $Q^2$ sets.

\begin{lemma}[Optimum for a fixed assignment of indices]\label{lem31}
Fix any assignment of test copies to indices.
The maximum number of test copies that can pass simultaneously under a labeling of the variable copies equals the maximum matching size.
A test copy passes if the original test accepts a label pair $(q,q')$ and its positions carry, in order, the labels $(q,q')$ for two coordinate blocks or $(q,q,q',q')$ for four coordinate blocks.
\end{lemma}
\begin{proof}
Given a labeling of the variable copies, select a corresponding set for each test copy that passes.
If two selected sets use the same variable copy, they use the same label at different indices.
By Lemma~\ref{lem30}, they are disjoint there.
All other elements have different position or variable-copy identifiers, and the padding elements are private to each test copy.
Thus the selected sets form a matching.

Conversely, any two candidate sets for the same test copy intersect in the first coordinate block.
If they use the same label there, they contain the same nonempty encoding block.
If the labels differ, the two encoding blocks intersect by Lemma~\ref{lem30}.
Hence the sets in a matching correspond to distinct test copies.
The same lemma shows that sets in the matching using the same variable copy must prescribe the same label for it.
Give these variable copies their prescribed labels and choose arbitrary labels for the others.
All selected test copies then pass.
\end{proof}

\subsection{Randomized reduction}\label{sec43}
\paragraph{Construction}
For each of the $|E_0|$ source tests, make $\Delta$ copies.
For each variable $v$, create $\deg(v)$ variable copies, each with $\Delta$ indices.
For each variable, assign its $\Delta\deg(v)$ incident test copies to these indices by a uniformly random bijection, choosing the bijections independently across variables.
Following Section~\ref{sec42}, construct the sets with two coordinate blocks.

\begin{lemma}\label{lem32}
For a YES instance, every assignment of indices gives a maximum matching size of at least $(1-\zeta)\Delta |E_0|$.
For a NO instance, with probability at least $5/6$, the random assignment of indices gives a maximum matching size of at most $2(1+\zeta)|E_0|$.
\end{lemma}
\begin{proof}
For a YES instance, take a labeling satisfying at least $(1-\zeta)|E_0|$ source tests and give all copies of each variable its label.
Under any assignment of indices, all $\Delta$ copies of each satisfied test pass.
Lemma~\ref{lem31} gives the lower bound.

For a NO instance, fix a labeling of all variable copies.
Temporarily assign each endpoint of each test copy independently to a uniformly random copy of the corresponding variable, and let $n_{\rm sat}$ be the number of test copies that pass.
In the original instance, independently choose a uniformly random copy of each variable and use its label.
The probability that a source test is satisfied equals the probability that any one of its copies passes under the independent assignment.
Every original labeling satisfies at most $\sigma |E_0|$ source tests, so $\mathbb E n_{\rm sat}\le \Delta |E_0|\sigma$.
Whether a test copy passes depends only on its own two endpoint assignments, so $n_{\rm sat}$ is a sum of independent indicators.
Take $\upsilon=1/(\Delta\sigma)>1$.
By independence, $\mathbb E \upsilon^{n_{\rm sat}}$ is the product over test copies of the factors $1+(\upsilon-1)\Pr(\mbox{the copy passes})$.
Applying $1+x\le {\rm e}^x$ to each factor gives
\[
\mathbb E \upsilon^{n_{\rm sat}}\le \exp\bigl((\upsilon-1)\mathbb E n_{\rm sat}\bigr)\le {\rm e}^{|E_0|} .
\]
For a variable with $\deg(v)$ copies, the counts of endpoints assigned to its copies have a multinomial distribution, whose most likely count vector is the balanced vector $(\Delta,\ldots,\Delta)$.
Indeed, if two copies have endpoint counts $d_1,d_2$ satisfying $d_1\ge d_2+2$, then moving one endpoint from the former to the latter multiplies the probability by $d_1/(d_2+1)>1$.
There are at most $\binom{(\Delta+1)\deg(v)}{\deg(v)}\le[{\rm e}(\Delta+1)]^{\deg(v)}$ possible count vectors, so the probability of balance is at least $[{\rm e}(\Delta+1)]^{-\deg(v)}$.
Condition on balance at every variable and then assign the endpoints received by each copy uniformly at random to its $\Delta$ indices.
This gives the random assignment of indices used in the construction.
Assignments at different variables are independent and the degrees sum to $2|E_0|$, so the probability of simultaneous balance is at least $[{\rm e}(\Delta+1)]^{-2|E_0|}$.

There are $2|E_0|$ variable copies and hence $Q^{2|E_0|}$ labelings.
Apply Markov's inequality to each fixed labeling, then take a union bound over all labelings.
Whether a test copy passes depends only on which variable copies receive its endpoints and does not depend on the order of the indices within each copy.
Dividing the union bound by the probability of simultaneous balance and applying Lemma~\ref{lem31} gives
\[
\begin{aligned}
\Pr\bigl\{{\rm OPT}>2(1+\zeta)|E_0|\bigr\}
 &\le Q^{2|E_0|}
       \frac{{\rm e}^{|E_0|}}{\upsilon^{2(1+\zeta)|E_0|}}
       [{\rm e}(\Delta+1)]^{2|E_0|}\\
 &=\exp\bigl(|E_0|[2\ln Q+3+2\ln(\Delta+1)-2(1+\zeta)\ln \upsilon]\bigr).
\end{aligned}
\]
The factor $2$ in the threshold comes from the logarithm $2|E_0|\ln Q$ of the number of labelings.
Since $\ln \Delta\le(\zeta^2/64)\ln Q$, we have $\ln \upsilon=(1-\zeta/8)\ln Q-\ln \Delta\ge(1-\zeta/4)\ln Q$.
Using $\ln(\Delta+1)\le\ln 2+\ln \Delta$, the coefficient of $\ln Q$ in the square brackets is at most
\[
2+\zeta^2/32-2(1+\zeta)(1-\zeta/4)=-3\zeta/2+17\zeta^2/32<0.
\]
Thus for all $|E_0|\ge 1$, once $k$ is sufficiently large, the probability is at most $1/6$.
This bounds the size of all matchings simultaneously.
\end{proof}

\paragraph{A decision algorithm from the matching construction}
Fix $0<\varepsilon_{\rm h}<1$.
Choose a sufficiently small rational $\zeta>0$ so that $(1-\zeta)/(1+\zeta)>1-\varepsilon_{\rm h}$ and $\zeta<1/10$.
Since $\Delta/k\to 1/2$, for every sufficiently large fixed $k$ the gap in Lemma~\ref{lem32} satisfies
\[
\frac{(1-\zeta)\Delta}{2(1+\zeta)}>\frac{(1-\varepsilon_{\rm h})k}{4}.
\]
Suppose that an algorithm achieves approximation factor $(1-\varepsilon_{\rm h})k/4$.
Generate the random assignment of indices and run the algorithm.
Answer YES if it outputs a valid matching of size greater than $2(1+\zeta)|E_0|$, and NO otherwise.
Use rejection sampling to generate the entries of each random permutation uniformly in sequence.
The expected sampling time has a polynomial upper bound.
If sampling takes more than $12$ times this bound, answer YES immediately.
By Markov's inequality, the probability of a timeout is at most $1/12$.
On a NO instance, the probability of answering YES is at most $1/6+1/12=1/4$.

\begin{proof}[Proof of Theorem~\ref{thm26}]
If the approximation algorithm is deterministic, then on a YES instance every assignment of indices preserves a matching of size at least $(1-\zeta)\Delta |E_0|$, and the strict gap ensures that the output exceeds the decision threshold.
The algorithm also answers YES on a timeout.
Hence a YES instance is always accepted, and a NO instance is rejected with probability at least $3/4$.
By the ${\rm NP}$-hardness of the source problem, ${\rm SAT}\in{\rm coRP}$, so ${\rm NP}\subseteq {\rm coRP}\subseteq{\rm coNP}$.
Taking complements gives ${\rm NP}={\rm coNP}={\rm RP}={\rm coRP}$.
Since ${\rm RP}\cap{\rm coRP}={\rm ZPP}$, it follows that ${\rm NP}={\rm ZPP}$, a contradiction.
\end{proof}
\begin{proof}[Proof of Theorem~\ref{thm27}]
If the approximation algorithm is randomized, use random bits independent of those used to sample the assignment of indices.
For every assignment of indices on a YES instance, the output matching exceeds the threshold whenever the algorithm meets its guarantee.
A timeout still gives a YES answer, so a YES instance is accepted with probability at least $2/3$.
A NO instance is rejected with probability at least $3/4$, hence ${\rm SAT}\in{\rm BPP}$.
Determine the values of the variables of the formula in sequence.
With the previously chosen values fixed, temporarily set the next variable to $0$ and decide whether the resulting formula is satisfiable.
If the answer is yes, set it to $0$.
Otherwise set it to $1$.
Divide a total error budget of $1/4$ equally among the decisions, use independent repetition and majority vote to meet the individual error bounds, and directly verify the final assignment.
For a satisfiable formula, all decisions are correct with probability at least $3/4$, in which case the assignment satisfies the formula.
For an unsatisfiable formula, the final verification always rejects.
Thus ${\rm SAT}\in{\rm RP}$, implying ${\rm NP}={\rm RP}$, a contradiction.
\end{proof}

\subsection{Deterministic reduction}\label{sec44}
\paragraph{Construction}
Choose a sufficiently large multiple of $\Delta$, denoted by $\chi$.
Make $\chi$ copies of each original test, for a total of $\chi|E_0|$ test copies.
Each source variable $v$ is incident to $\chi\deg(v)$ test copies.
Create two groups of variable copies for it, with $\chi\deg(v)/\Delta$ copies per group and $\Delta$ indices per variable copy.
In each group, assign the test copies incident to $v$ bijectively to the indices of that group's variable copies.
Each test copy then gives an edge at $v$ joining the two groups.
Write $V_v$ for the vertex set of this bipartite graph.
It has $n_v=|V_v|=2\chi\deg(v)/\Delta$ vertices and hence $\Delta n_v/2$ edges.
The $\chi$ copies of the same original test form a type.
Use $\theta_-=Q^{-1-\zeta/4}$ and $\theta_+=Q^{-\zeta/16}$ as the lower and upper vertex-density thresholds, respectively, and use $\kappa=Q^{-1+\zeta/4}$ to bound the fraction of edges that may be designated.
At each variable, use the assignment of indices given by the following lemma.
Then apply the construction of Section~\ref{sec42} with four coordinate blocks.

\begin{lemma}\label{lem33}
At each variable $v$, one can deterministically choose an assignment of indices satisfying the following inequality whenever $|V'|\le \theta_+ n_v$ for a vertex set $V'\subseteq V_v$ and $|E'|\le\kappa \Delta n_v/2$ for a set $E'$ of test copies that is a union of types.
\[
 e(V')+e_{E'}(V')\le (1+\zeta)\max\{|V'|,\lceil \theta_- n_v\rceil\}.
\]
Here $e(V')$ is the number of edges with both endpoints in $V'$, and $e_{E'}(V')$ counts those edges that belong to $E'$.
Parallel edges are counted separately according to their test copies.
We can also choose $\chi$ so that $Q/n_v\le 1/\Delta$ for all variables.
For fixed $k,\zeta$, the construction at each variable takes constant time.
\end{lemma}
\begin{lemma}\label{lem34}
In the deterministic construction above, the maximum matching size is at least $(1-\zeta)\chi|E_0|$ for a YES instance and at most $(2+3\zeta)\chi|E_0|/\Delta$ for a NO instance.
\end{lemma}
\begin{proof}
For a YES instance, take a labeling that satisfies at least $(1-\zeta)|E_0|$ original tests.
Give both groups of copies of each variable its label.
If an original test is satisfied by $(q,q')$, then each of its $\chi$ copies receives the labels $(q,q,q',q')$ at its four positions.
Lemma~\ref{lem31} therefore gives a matching of size at least $(1-\zeta)\chi|E_0|$.

For a NO instance, take any matching and use Lemma~\ref{lem31} to extend the labels it prescribes to a labeling of all variable copies.
If label $q$ occurs in the two groups of $v$ more than $\theta_+n_v$ times altogether, include it in the list for $v$.
Since the label frequencies sum to $1$, each nonempty list has length less than $1/\theta_+$.

First consider passing test copies whose labels at both endpoints belong to their respective lists.
For each source variable, independently choose a label uniformly from its list.
If the list is empty, choose an arbitrary label.
Each label in a nonempty list is chosen with probability at least $\theta_+$, so the two endpoint labels of each such copy are both chosen with probability at least ${\theta_+}^2$.
In that event its original test is satisfied.
Under any source labeling, the satisfied original tests have at most $\sigma\chi|E_0|$ copies in total, so there are at most $\sigma\chi|E_0|/{\theta_+}^2$ passing copies of this kind.

Let $E_{v,q}$ be the set of test copies incident to $v$ whose original test can be satisfied by $q$ together with some label on the list at the opposite endpoint.
This set is a union of types.
For each left variable $v$, maximize $|E_{v,q}|$ by choosing a label $q$, and choose labels from the lists of the right variables as above.
For each copy in $E_{v,q}$, the right endpoint chooses, with probability at least $\theta_+$, a list label that together with $q$ satisfies the original test.
Summing over the left variables $v$ gives
\[
 \sum_{v\mbox{ on the left}}\max_q|E_{v,q}|
 \le \sigma\chi|E_0|/\theta_+.
\]
Exchanging the two sides gives the same upper bound.
If a variable $v$ satisfies $\max_q|E_{v,q}|>\kappa \Delta n_v/2$, discard all $\Delta n_v/2$ copies incident to it.
This number is less than $\max_q|E_{v,q}|/\kappa$, so summing over both sides gives at most $2\sigma\chi|E_0|/(\kappa \theta_+)$ discarded copies.

Among the remaining passing copies, each copy outside the first class has at least one endpoint whose label is absent from its list.
Fix a remaining variable $v$.
For each label $q$ absent from its list, let $V_q$ be the set of variable copies at $v$ carrying that label.
If at $v$ a passing test copy uses $q$, then the two variable copies it uses at $v$ both carry $q$, so its edge is counted in $e(V_q)$.
If both endpoint labels are absent from their respective lists, the copy appears once in the ordinary internal-edge count at each endpoint and is therefore counted at least twice.
If only the label at $v$ is absent from its list, then the opposite endpoint label belongs to its list, so at $v$ the copy is counted in both $e(V_q)$ and $e_{E_{v,q}}(V_q)$.

At $v$, we have $|V_q|\le \theta_+n_v$ and $|E_{v,q}|\le\kappa \Delta n_v/2$.
Apply Lemma~\ref{lem33} to each label absent from the list.
Since the sets $V_q$ are pairwise disjoint and there are at most $Q$ labels, the total count is at most
\[
 (1+\zeta)\sum_q\bigl(|V_q|+\lceil \theta_-n_v\rceil\bigr)
 \le (1+\zeta)\bigl(n_v+Q\lceil \theta_-n_v\rceil\bigr).
\]
Since $\sum_v n_v=4\chi|E_0|/\Delta$ and $Q/n_v\le 1/\Delta$, we have
\[
 \sum_v\bigl(n_v+Q\lceil \theta_-n_v\rceil\bigr)
 \le (1+Q\theta_-+1/\Delta)\,\frac{4\chi|E_0|}{\Delta}.
\]
Each remaining passing copy with at least one label outside its endpoint's list is counted at least twice.
Dividing the total count by two and adding the bounds for the first two classes gives
\[
 \frac{{\rm OPT}}{\chi|E_0|}
 \le \frac{\sigma}{{\theta_+}^2}+\frac{2\sigma}{\kappa \theta_+}
    +\frac{2(1+\zeta)}{\Delta}(1+Q\theta_-+1/\Delta)
 \le \frac{2+3\zeta}{\Delta}.
\]
To verify the last inequality, substitute the parameter definitions to obtain $\sigma/{\theta_+}^2=Q^{-1+\zeta/4}$ and $\sigma/(\kappa \theta_+)=Q^{-\zeta/16}$.
Since $\Delta\le Q^{\zeta^2/64}$ and $0<\zeta<1/10$, both terms are $o(1/\Delta)$.
Also $Q\theta_-=Q^{-\zeta/4}\to 0$, so for sufficiently large $k$ the right-hand side is at most $(2+3\zeta)/\Delta$.
\end{proof}

\begin{proof}[Proof of Theorem~\ref{thm28}]
Fix $0<\varepsilon_{\rm h}<1$ and choose a sufficiently small rational $0<\zeta<1/10$ so that $2(1-\zeta)/(2+3\zeta)>1-\varepsilon_{\rm h}$.
Since $\Delta/k\to1/4$, for every sufficiently large fixed $k$ we have $(1-\zeta)\Delta/(2+3\zeta)>(1-\varepsilon_{\rm h})k/8$.
Suppose that a deterministic polynomial-time algorithm achieves the approximation factor $(1-\varepsilon_{\rm h})k/8$.
By Lemma~\ref{lem34}, on a YES instance the size of its output matching must exceed $(2+3\zeta)\chi|E_0|/\Delta$.
On a NO instance, the maximum matching size is at most this threshold.
The assignment of indices in Lemma~\ref{lem33} can be constructed deterministically.
Hence comparing the output with the threshold decides the ${\rm NP}$-hard source problem in deterministic polynomial time, implying ${\rm P}={\rm NP}$, a contradiction.
\end{proof}

\begin{proof}[Proof of Lemma~\ref{lem33}]
At each variable $v$, independently choose a uniformly random permutation for each of its two groups.
Fix $V',E'$ and write the density of $V'$ as $\theta=|V'|/n_v$.
First assume $\theta_-\le \theta\le \theta_+$.
Consider a fixed collection of distinct edges.
In each group, draw endpoints without replacement from the indices of the vertices, with the same number of indices initially available at every vertex.
Conditional on all previously specified edges lying inside $V'$, every index already used in either group belongs to a vertex in $V'$.
Thus the conditional probability that the next endpoint belongs to $V'$ is at most the fraction of vertices in this group that belong to $V'$.
The two permutations are independent, and the conditioning event is the intersection of the two within-group events.
Hence the conditional probability that both endpoints of the next edge lie in $V'$ is at most the product of the two fractions.
Since the two groups have equal size, the arithmetic mean of their fractions is $\theta$, so their product is at most $\theta^2$.

Take $\upsilon\ge 1$.
In $\upsilon^{e(V')+e_{E'}(V')}$, an internal edge that belongs to $E'$ contributes a factor of $\upsilon^2$, and any other internal edge contributes a factor of $\upsilon$.
All remaining edges contribute $1$.
Expand the product of these factors using the indicators that individual edges lie inside $V'$.
Each term has a nonnegative coefficient and can be nonzero only when all edges selected in it lie in $V'$.
Each additional selected edge multiplies the probability bound by $\theta^2$.
Therefore
\[
\begin{aligned}
\mathbb E \upsilon^{e(V')+e_{E'}(V')}
 &\le \bigl(1+\theta^2(\upsilon-1)\bigr)^{\Delta n_v/2-|E'|}
       \bigl(1+\theta^2(\upsilon^2-1)\bigr)^{|E'|}\\
 &\le \exp\bigl(\Delta \theta |V'|\upsilon(1+\kappa \upsilon)/2\bigr).
\end{aligned}
\]
The last step applies $\ln(1+x)\le x$ to each factor and substitutes $|E'|\le\kappa \Delta n_v/2$ and $\theta n_v=|V'|$.
Take $\upsilon=\theta^{-1+\zeta/2}$.
From $\theta\le \theta_+$ and $\Delta\le Q^{\zeta^2/64}$ we obtain
\[
 \Delta \theta \upsilon
 =\Delta \theta^{\zeta/2}
 \le \Delta {\theta_+}^{\zeta/2}
 \le Q^{-\zeta^2/64}.
\]
Also, $\theta\ge \theta_-$ and $\zeta<1$ give
\[
 \Delta \theta\kappa \upsilon^2
 =\Delta\kappa \theta^{-1+\zeta}
 \le \Delta\kappa {\theta_-}^{-1+\zeta}
 =\Delta Q^{-\zeta/2-\zeta^2/4}
 \le \Delta Q^{-\zeta/2}.
\]
Thus for sufficiently large $k$ we have $\mathbb E \upsilon^{e(V')+e_{E'}(V')}\le {\rm e}^{|V'|}$.
Fix $E'$ and an integer $n'=|V'|$.
Apply Markov's inequality to each such $V'$ and take a union bound over all $\binom{n_v}{n'}\le({\rm e}/\theta)^{n'}$ sets.
The failure probability is at most
\[
 ({\rm e}/\theta)^{n'} {\rm e}^{n'} \upsilon^{-(1+\zeta)n'}
 =[{\rm e}^2\theta^{\zeta(1-\zeta)/2}]^{n'}
 \le [{\rm e}^2{\theta_+}^{\zeta(1-\zeta)/2}]^{n'}
 \le 2^{-n'}.
\]
The original variable has constant degree, so there are at most $2^{\deg(v)}$ unions of types.
Since $n_v=2\chi\deg(v)/\Delta$, we can choose $\chi$ sufficiently large that
\[
 2^{\deg(v)}\sum_{n'\ge\lceil \theta_-n_v\rceil}2^{-n'}<1.
\]
The degrees on both sides depend only on the fixed parameters, so the same $\chi$ works for all variables.
Since $\theta_-<\theta_+$, we can also choose $\chi$ so that $\lceil \theta_-n_v\rceil\le \theta_+n_v$ and $Q/n_v\le 1/\Delta$ hold for every variable.
If $|V'|<\theta_-n_v$, enlarge the set to $\lceil \theta_-n_v\rceil$ vertices.
Since $e(V')$ and $e_{E'}(V')$ are nondecreasing as $V'$ grows, the lemma's inequality follows.
Thus the required assignment of indices exists.
For fixed $k,\zeta$, the variable degrees and $\chi$ are constants.
We can therefore find an assignment by enumerating the two group permutations and checking the conditions in constant time per variable.
\end{proof}
\noindent\section*{AI Acknowledgement.}\quad
We used GPT-6.2 Astra for this research, working in parallel across multiple Dot cloud sessions and a local Codex environment. All the results have been formally verified in Lean (See https://github.com/jiaxuanma0311-prog/weighted-ksp-lean). We have retained logs of our conversations with the AI, which include the key prompts we provided to the AI concerning the desing of the algoritm and the lower bound. We are gratefull to the AI for its assistance in completing nearly all detailed proofs; however, the core ideas are our own. We take full responsibility for the correctenes of the results in this paper. This is the first draft of the paper produced with AI assistance, and we will continue to revise it.

\renewcommand{\refname}{References}
\bibliographystyle{abbrvnat}
\bibliography{weighted-ksp-references}

\providecommand{\noopsort}[1]{}
\begin{thebibliography}{23}
\providecommand{\natexlab}[1]{#1}
\providecommand{\url}[1]{\texttt{#1}}
\expandafter\ifx\csname urlstyle\endcsname\relax
  \providecommand{\doi}[1]{doi: #1}\else
  \providecommand{\doi}{doi: \begingroup \urlstyle{rm}\Url}\fi

\bibitem[Arkin and Hassin(1998)]{AH98}
E.~M. Arkin and R.~Hassin.
\newblock On local search for weighted {$k$}-set packing.
\newblock \emph{Mathematics of Operations Research}, 23\penalty0 (3):\penalty0
  640--648, 1998.

\bibitem[Berman(2000)]{Ber00}
P.~Berman.
\newblock A {$d/2$} approximation for maximum weight independent set in
  {$d$}-claw free graphs.
\newblock In \emph{Algorithm Theory---SWAT 2000}, pages 214--219, 2000.

\bibitem[Berman and Krysta(2003)]{BK03}
P.~Berman and P.~Krysta.
\newblock Optimizing misdirection.
\newblock In \emph{Proceedings of the Fourteenth Annual ACM--SIAM Symposium on
  Discrete Algorithms}, pages 192--201, 2003.

\bibitem[Chan and Lau(2012)]{CL12}
Y.~H. Chan and L.~C. Lau.
\newblock On linear and semidefinite programming relaxations for hypergraph
  matching.
\newblock \emph{Mathematical Programming}, 135:\penalty0 123--148, 2012.

\bibitem[Chandra and Halld{\'o}rsson(2001)]{CH01}
B.~Chandra and M.~M. Halld{\'o}rsson.
\newblock Greedy local improvement and weighted set packing approximation.
\newblock \emph{Journal of Algorithms}, 39\penalty0 (2):\penalty0 223--240,
  2001.

\bibitem[Cygan(2013)]{Cyg13}
M.~Cygan.
\newblock Improved approximation for {$3$}-dimensional matching via bounded
  pathwidth local search.
\newblock In \emph{2013 IEEE 54th Annual Symposium on Foundations of Computer
  Science}, pages 509--518, 2013.

\bibitem[Feldman and Ward(2026)]{FW26}
M.~Feldman and J.~Ward.
\newblock Submodular maximization over a matroid {$k$}-intersection:
  Multiplicative improvement over greedy.
\newblock In \emph{53rd International Colloquium on Automata, Languages, and
  Programming}, volume 374 of \emph{LIPIcs}, 2026.

\bibitem[F{\"u}rer and Yu(2014)]{FY14}
M.~F{\"u}rer and H.~Yu.
\newblock Approximating the {$k$}-set packing problem by local improvements.
\newblock In \emph{Combinatorial Optimization: Third International Symposium,
  ISCO 2014}, volume 8596 of \emph{Lecture Notes in Computer Science}, pages
  408--420, 2014.

\bibitem[Hazan et~al.(2006)Hazan, Safra, and Schwartz]{HSS06}
E.~Hazan, S.~Safra, and O.~Schwartz.
\newblock On the complexity of approximating {$k$}-set packing.
\newblock \emph{Computational Complexity}, 15\penalty0 (1):\penalty0 20--39,
  2006.

\bibitem[Hochbaum(1983)]{Hoc83}
D.~S. Hochbaum.
\newblock Efficient bounds for the stable set, vertex cover and set packing
  problems.
\newblock \emph{Discrete Applied Mathematics}, 6\penalty0 (3):\penalty0
  243--254, 1983.

\bibitem[Karp(1972)]{Kar72}
R.~M. Karp.
\newblock Reducibility among combinatorial problems.
\newblock In R.~E. Miller and J.~W. Thatcher, editors, \emph{Complexity of
  Computer Computations}, pages 85--103. Plenum Press, 1972.

\bibitem[Lee and Manurangsi(2024)]{LM24}
E.~Lee and P.~Manurangsi.
\newblock Hardness of approximating bounded-degree {Max 2-CSP} and independent
  set on {$k$}-claw-free graphs.
\newblock In \emph{15th Innovations in Theoretical Computer Science
  Conference}, volume 287 of \emph{LIPIcs}, pages 71:1--71:17, 2024.

\bibitem[Lee et~al.(2025)Lee, Svensson, and Thiery]{LST25}
E.~Lee, O.~Svensson, and T.~Thiery.
\newblock Asymptotically optimal hardness for {$k$}-set packing and
  {$k$}-matroid intersection.
\newblock In \emph{Proceedings of the 57th Annual ACM Symposium on Theory of
  Computing}, pages 54--61, 2025.

\bibitem[Minzer and Zheng(2024)]{MZ24}
D.~Minzer and K.~Z. Zheng.
\newblock Near optimal alphabet-soundness tradeoff {PCP}s.
\newblock In \emph{Proceedings of the 56th Annual ACM Symposium on Theory of
  Computing}, pages 15--23, 2024.

\bibitem[Minzer and Zheng(2026)]{MZ26}
D.~Minzer and K.~Z. Zheng.
\newblock Near optimal hardness of approximating {$k$}-{CSP}.
\newblock In \emph{Proceedings of the 58th Annual ACM Symposium on Theory of
  Computing}, pages 72--83, 2026.

\bibitem[Neuwohner(2021)]{Neu21}
M.~Neuwohner.
\newblock An improved approximation algorithm for the maximum weight
  independent set problem in {$d$}-claw free graphs.
\newblock In \emph{38th International Symposium on Theoretical Aspects of
  Computer Science}, volume 187 of \emph{LIPIcs}, pages 53:1--53:20, 2021.

\bibitem[Neuwohner(2023)]{Neu23}
M.~Neuwohner.
\newblock Passing the limits of pure local search for weighted {$k$}-set
  packing.
\newblock In \emph{Proceedings of the 2023 Annual ACM--SIAM Symposium on
  Discrete Algorithms}, pages 1090--1137, 2023.

\bibitem[Padberg(1973)]{Pad73}
M.~W. Padberg.
\newblock On the facial structure of set packing polyhedra.
\newblock \emph{Mathematical Programming}, 5:\penalty0 199--215, 1973.

\bibitem[Schrijver(1986)]{Sch86}
A.~Schrijver.
\newblock \emph{Theory of Linear and Integer Programming}.
\newblock John Wiley \& Sons, 1986.

\bibitem[Singer and Thiery(2026)]{ST26}
N.~Singer and T.~Thiery.
\newblock Submodular maximization over many matroids via ordered local search.
\newblock \href{https://arxiv.org/abs/2607.00843}{arXiv:2607.00843}, 2026.

\bibitem[Taziki and Zenklusen(2026)]{TZ26}
M.~Taziki and R.~Zenklusen.
\newblock Improved approximation for weighted {$k$}-set packing via a simple
  two-phase approach.
\newblock \href{https://arxiv.org/abs/2611.20724}{arXiv:2611.20724}, 2026.

\bibitem[Thiery and Ward(2023)]{TW23}
T.~Thiery and J.~Ward.
\newblock An improved approximation for maximum weighted {$k$}-set packing.
\newblock In \emph{Proceedings of the 2023 Annual ACM--SIAM Symposium on
  Discrete Algorithms}, pages 1138--1162, 2023.

\bibitem[{\noopsort{zzzz}}Adler and Beling(1992)]{AB92}
I.~{\noopsort{zzzz}}Adler and P.~A. Beling.
\newblock Polynomial algorithms for {LP} over a subring of the algebraic
  integers with applications to {LP} with circulant matrices.
\newblock \emph{Mathematical Programming}, 57:\penalty0 121--143, 1992.

\end{thebibliography}
\end{document}